\RequirePackage{graphicx}  
\documentclass[aps, twocolumn, superscriptaddress, nofootinbib, floatfix]{revtex4-2}

\usepackage{tikz}
\usepackage{xcolor}
\usepackage[subfigure]{graphfig}
\usepackage[normalem]{ulem} 
\usepackage{wrapfig}
\usepackage{amsmath}
\usepackage{amsfonts}
\usepackage{amssymb}
\usepackage{booktabs}
\usepackage{multirow}
\usepackage{slashed}
\usepackage{physics}
\usepackage{tabularx}
\usepackage{soul}
\usepackage{ulem}
\usepackage{hhline}
\usepackage{float}
\usepackage{enumitem}
\usepackage[colorlinks,pdfusetitle]{hyperref}
\hypersetup{colorlinks=true,allcolors=[rgb]{0,0.0,1.0}}
\usepackage{longtable}
\usepackage{relsize}
\usepackage{verbatim}
\usepackage{todonotes}

\usepackage{nccmath}
\usepackage{esvect}

\newcommand\befs{\begin{figure*}[ht!]}
\newcommand\eefs[1]{\label{fig:#1}\end{figure*}}
\newcommand\bef{\begin{figure}[ht!]}
\newcommand\eef[1]{\label{fig:#1}\end{figure}}
\newcommand\beq{\begin{equation}}
\newcommand\eeq[1]{\label{#1}\end{equation}}
\newcommand\beqa{\begin{eqnarray}}
\newcommand\eeqa[1]{\label{#1}\end{eqnarray}}
\newcommand\bet{\begin{table}}
\newcommand\eet[1]{\label{tb:#1}\end{table}}
\newcommand\bets{\begin{table*}}
\newcommand\eets[1]{\label{tb:#1}\end{table*}}

\newcommand{\emailsymbol}[3]{%
  \texorpdfstring{%
    \textsuperscript{%
      \href{mailto:#1}{\textcolor{#2}{#3}}%
    }%
  }{}%
}

\newcommand{\emailnote}[3]{%
  \begingroup
  \renewcommand{\thefootnote}{\textcolor{#2}{#3}}%
  \footnotetext{\href{mailto:#1}{#1}}%
  \endgroup
}

\def\be{\begin{equation}}
\def\ee{\end{equation}}
\newcommand{\bea}{\begin{eqnarray}}
\newcommand{\eea}{\end{eqnarray}}
\newcommand{\ba}{\begin{align}}
\newcommand{\ea}{\end{align}}

\newcommand{\nn}{\nonumber}

\newcommand{\gate}[1]{\ensuremath{\mathsf{#1}}}

\usepackage[ruled,vlined,linesnumbered,noresetcount]{algorithm2e}
\usepackage{graphicx}
\graphicspath{{figures/}}
\usepackage{xcolor}
\usepackage{braket}
\definecolor{darkgreen}{RGB}{0,100,0}

\begin{document}

\widetext

\title{ $2+1$D SU$(2)$ Gauge Theory with Dynamical Matter via\\ Intelligent Hardware-Efficient Quantum Computing} 

\newcommand{\UMD}{Department of Physics, University of Maryland, College Park, MD 20742, USA}\affiliation{\UMD}
\newcommand{\NMSU}{Department of Physics, New Mexico State University, Las Cruces, NM 88003, USA}\affiliation{\NMSU}
\newcommand{\RBRC}{RIKEN-BNL Research Center, Brookhaven National Laboratory, Upton, NY 11973, USA}\affiliation{\RBRC}
\newcommand{\BNL}{Physics Department, Brookhaven National Laboratory, Upton, NY 11973, USA}\affiliation{\BNL}
\newcommand{\MMC}{Department of Computer Science and Data Science, Meharry Medical College, Nashville, TN 37208, USA}\affiliation{\MMC}
\newcommand{\CSIBNL}{Computational Science Department, Brookhaven National Laboratory, Upton, New York 11973, USA}\affiliation{\CSIBNL}

\author{Paulo~F.~Bedaque}\affiliation{\UMD}
\author{Juan~Antonio~Gil~Fraile}\affiliation{\NMSU}
\author{Md~Habib~E~Islam}\affiliation{\NMSU}
\author{Taku~Izubuchi}\affiliation{\RBRC}\affiliation{\BNL}
\author{Methun~Kamruzzaman}\affiliation{\MMC}
\author{Raza~Sabbir~Sufian%
\emailsymbol{gluon2025@gmail.com}{red}{$\bigstar$}}
\affiliation{\NMSU}
\affiliation{\RBRC}
\affiliation{\BNL}
\author{Kwangmin~Yu%
\emailsymbol{kyu@bnl.gov}{red}{$\blacklozenge$}}
\affiliation{\CSIBNL}

\begin{abstract} \setlength{\parindent}{0pt}
SU$(2)$ gauge theory in $2+1$D provides a minimal setting for
confinement and string breaking with electric flux and magnetic
plaquette dynamics. Using a physics-informed and AI-assisted workflow,
we compute real-time flux-string dynamics with dynamical fermions on
IBM's superconducting processors with remarkable precision.
Gauge-invariant measurements track string evolution between static
charges at opposite lattice corners, with simultaneous screening and vanishing
flux on all links signaling string breaking. We benchmark against exact
evolution in the full gauge-invariant sectors after electric flux
truncation and examine higher flux cutoffs. Our workflow combines
Krylov reduction with direct circuit synthesis, avoiding Trotterization
errors, while circuit optimization reduces native \gate{CZ} counts by
$61$--$73\%$ for the joint measurement on one and two plaquettes.
This lays the groundwork for AI-assisted quantum computations of
quantum chromodynamics, where rising classical costs motivate the
pursuit of quantum advantage.

\end{abstract}

\maketitle
\emailnote{\textcolor{darkgreen}{gluon2025@gmail.com}}{red}{$\bigstar$}
\emailnote{\textcolor{darkgreen}{kyu@bnl.gov}}{red}{$\blacklozenge$}

{\it Introduction.--} Feynman proposed the concept of quantum computing (QC) by  arguing that quantum systems are best simulated by quantum machines,  laying the foundation for the field in~\cite{Feynman:1981tf}. Around  the same time, he also pointed to the central difficulty of  non-Abelian gauge theories and investigated SU(2) pure gauge theory in $2+1$D~\cite{Feynman:1981ss}. While string-breaking dynamics play 
a fundamental role in high energy particle collisions and the 
evolution of matter in the early universe 
(see~\cite{Casher:1978wy,Andersson:1983ia,Aoki:2006we,Boyanovsky:2006bf} 
and references in the reviews~\cite{Halimeh:2025vvp,Bauer:2026rvd}), 
more than four decades after Feynman's attempt in~\cite{Feynman:1981ss}, the real-time dynamics of confinement, string breaking, and meson and baryon production in quantum chromodynamics (QCD) remain difficult to calculate even with nonperturbative lattice QCD. In particular, the inclusive real-time dynamics of  string breaking cannot be directly accessed through Euclidean lattice  QCD, as their extraction requires an exponentially ill-conditioned 
analytic continuation~\cite{Alexandru:2016gsd,Nagata:2021ugx,
Bauer:2025nzf,Bauer:2026rvd}. One of the fundamental motivations for pursuing QC is that quantum computers can encode quantum many-body states with their unitary evolution, offering an inherent potential advantage over classical approaches to confinement, string breaking, and real-time gauge dynamics.

Given the limits of present quantum hardware, classical simulations, including tensor networks~\cite{Vidal:2003pmm,Markov:2008bjh}, have played
a central role in studies of $2+1$D $\mathbb{Z}_2$~\cite{DiMarcantonio:2025cmf,Bacciconi:2026qrs}
and U$(1)$ gauge theories~\cite{Paulson:2020zjd,Tian:2025mbv,Ale:2025sxz,Cao:2026qky,Majcen:2026sfm}, SU$(3)$ Yang-Mills theory in $3+1$D~\cite{Jha:2026luy}, 
 SU$(2)$ with dynamical fermions in $1+1$D~\cite{Kuhn:2015zqa,Gupta:2026tcg}
and $2+1$D~\cite{Cataldi:2025cyo}. Entanglement growth can limit the lattice sizes and evolution times accessible to tensor networks, motivating
real-time studies on quantum hardware. Abelian hardware studies include $\mathbb{Z}_2$ in $1+1$D~\cite{De:2024smi,Alexandrou:2025vaj}
and $2+1$D on Google's Sycamore~\cite{Cochran:2024rwe},
trapped ions~\cite{Xu:2026ibi}, and IBM  for the $\mathbb{Z}_2$
Higgs model~\cite{Cobos:2025krn}. In $2+1$D U$(1)$, experiments include string breaking on a Rydberg array~\cite{Gonzalez-Cuadra:2024xul} and digital simulations~\cite{Crippa:2024hso,Rosanowski:2025nck,Gandon:2026das,Joshi:2026hfe}. Non-Abelian hardware studies include pure-gauge SU$(2)$~\cite{Klco:2019evd,Chen:2026tvd,John:2026gut,Ciavarella:2026tau} and SU$(3)$~\cite{Ciavarella:2021nmj,Hayata:2024fnh}, and $1+1$D theories
with dynamical fermions~\cite{Atas:2021ext,Ciavarella:2024lsp,Than:2024zaj},
including SU$(3)$ on IBM hardware after eliminating the gauge
fields~\cite{Atas:2022dqm}.  A very recent study used six superconducting fluxonium qubits to investigate
ground-state string breaking in $(2+1)$D SU$(2)$ gauge theory with
dynamical fermions~\cite{Liegener:2026gtl}. On a plaquette reduced to two dynamical sites and two effective links, it identified the fermion masses and gauge couplings for which string breaking is energetically favored.  For U$(1)$ and SU$(N)$, a practical route to quantum hardware is to retain a finite set of electric-flux states on each link, such as electric flux truncation~\cite{Zohar:2014qma},
quantum link models~\cite{Chandrasekharan:1996ih}, fuzzy gauge
theories~\cite{Alexandru:2023qzd}, finite-group
approximations~\cite{Haase:2020kaj,Gustafson:2022xdt}, and
$q$-deformed formulations~\cite{Zache:2023dko}.

{\it Motivation for the present work and essence of AI.--} 
Non-Abelian gauge symmetry, dynamical fermions, and real-time evolution
together challenge current quantum hardware. The key step beyond
pure-gauge plaquettes and $1$D matter systems is to treat fermion motion and transverse flux dynamics together. Tracking how the resulting quark-antiquark pairs screen the color sources develops a capability needed for real-time studies of QCD.  Realizing $2+1$D SU$(2)$ gauge dynamics with dynamical matter on quantum
hardware is a concrete step toward $2+1$D SU$(3)$ and the long-term goal
of using quantum processors to study real-time phenomena in nuclear and
high energy physics at scales beyond classical computing. We take this step on one- and two-plaquette lattices by computing  $2+1$D SU$(2)$ gauge theory with
dynamical fermions on superconducting qubits.

To carry out this calculation on quantum hardware, we take assistance of physics-informed AI. As we will see, even on small $2+1$D lattices, the gauge-invariant space grows rapidly: an encoding can fit the state space into fewer qubits yet require more gates for time evolution than current hardware can reliably execute. Estimates show that the challenge
will be much greater for SU$(3)$~\cite{Mathis:2020fuo,Murairi:2022zdg,Balaji:2025afl}. AI-assisted algorithms can therefore play a critical role in exploiting symmetries, identifying dynamically relevant subspaces, optimizing quantum encodings, and minimizing circuit depth and gate counts with controlled physical approximations~\cite{Murairi:2022zdg,Balaji:2025afl,Rhodes:2024zbr}.  This need for algorithmic efficiency persists beyond current devices: fault tolerance suppresses hardware errors, but even a processor with $\mathcal{O}(10^2)$ logical qubits and a budget of $\mathcal{O}(10^8)$ gates remains resource-constrained~\cite{DiMeglio:2023nsa,Shaw:2020udc}. AI-assisted optimization may therefore be essential to translating the
physics of non-Abelian gauge theories into reliable quantum calculations of string breaking and hadron formation within
realistic hardware budgets.
 
\begin{figure}[t]
    \centering
    \includegraphics[height=4cm, width=0.8\columnwidth]{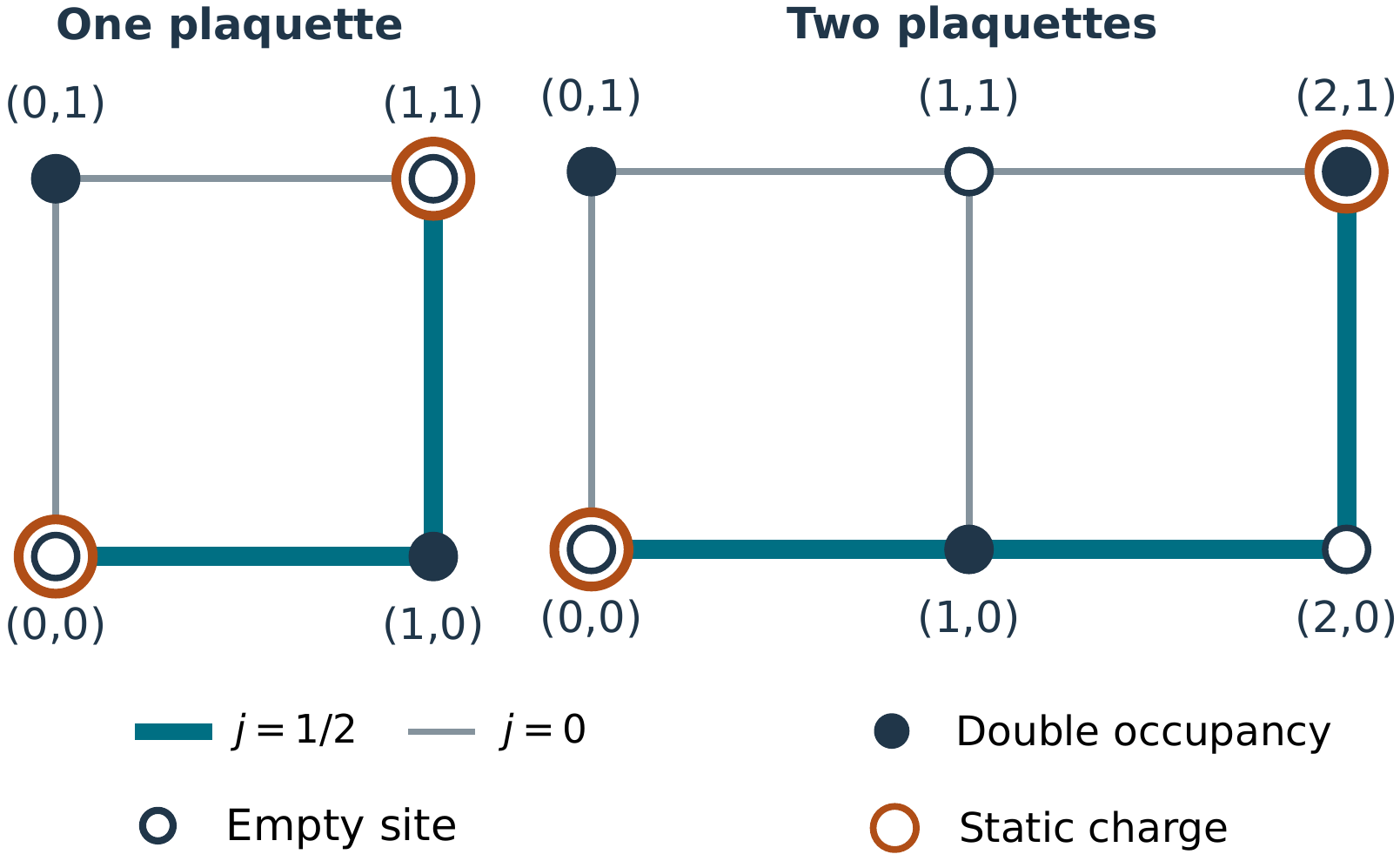}
    \vspace{-3mm}
    \caption{Initial string states on one plaquette and two adjacent plaquettes, both with open boundary conditions. Sites are labeled by $\mathbf n=(n_x,n_y)$. Rings mark
    static fundamental charges, which do not count toward site occupation.
    Open and filled circles denote zero and two dynamical fermions, single occupancy arises through hopping. Thick links carry
    $j=\tfrac12$ along the initial string; thin links carry $j=0$.}
    \vspace{-3mm}
    \label{fig:initial-flux-patches}
\end{figure}

{\it Hamiltonian, qubit encoding, and observables.--}
We consider the Kogut-Susskind Hamiltonian
\cite{Kogut:1974ag,Susskind:1976jm} for a $2+1$-dimensional SU(2) gauge theory with one species of staggered fermions on finite square lattices: 
\begingroup
\setlength{\abovedisplayskip}{4pt}
\setlength{\abovedisplayshortskip}{4pt}
\setlength{\belowdisplayskip}{4pt}
\setlength{\belowdisplayshortskip}{4pt}
\bea \label{eq:Hamiltonian}
    H &=& -\frac{1}{2a}\sum_{\mathbf{n}, \alpha, \beta}\bigg[i\hat{\psi}^{\dagger}_{\mathbf{n},\alpha}\hat{U}^{\alpha\beta}_{\mathbf{n},\mathbf{\mu}_{x}}\hat{\psi}_{\mathbf{n}+\mathbf{\mu}_{x},\beta}+(-1)^{n_{x}+n_{y}}\nn \\
    &&\hat{\psi}^{\dagger}_{\mathbf{n},\alpha}\hat{U}^{\alpha\beta}_{\mathbf{n},\mathbf{\mu}_{y}}\hat{\psi}_{\mathbf{n}+\mathbf{\mu}_{y},\beta}+\text{h.c}\bigg]+ m\sum_{\mathbf{n},\alpha}(-1)^{n_{x}+n_{y}}\nn \\
    &&\hat{\psi}^{\dagger}_{\mathbf{n},\alpha}\hat{\psi}_{\mathbf{n},\alpha}+ g_{E}\sum_{\mathbf{n},k}\hat{E}^{2}_{\mathbf{n},\mathbf{\mu}_{k}}-g_{B}\sum_{\square}(\hat{U}_{\square}+\hat{U}^{\dagger}_{\square}).
\eea 
\endgroup
Here $a$ is the lattice spacing, $\mathbf n=(n_x,n_y)$ labels a site,
$\mathbf{\mu}_k$ is a unit step in direction $k=x,y$, and $\alpha,\beta=1,2$ label the fundamental SU$(2)$ colors. The sums are restricted to the open lattice patch. The first two terms describe staggered fermion hopping through the link operator $\hat U_{\mathbf n,\mathbf{\mu}_k}$. The mass term couples the local occupation
$\sum_\alpha\hat\psi^\dagger_{\mathbf n,\alpha}\hat\psi_{\mathbf n,\alpha}$ to the site parity $(-1)^{n_x+n_y}$. We use the electric basis $\lvert j,m_L,m_R\rangle$, where $m_L$ and $m_R$ are the color indices in the tail and head of the oriented links.
The quadratic Casimir $\hat E^2$ has eigenvalue $j(j+1)$. We use
$j_{\max}=\tfrac12$~\cite{Zohar:2014qma} and test effect of $j_{\max}=1,\tfrac32$ flux 
 in Appendix~\ref{app:one-plaquette-flux-cutoff}. The magnetic plaquette
operator $\hat U_\square=\sum_{\alpha,\beta,\gamma,\delta}\hat{U}^{\alpha\beta}_{\mathbf{n},\mathbf{\mu}_{x}}\hat{U}^{\beta\gamma}_{\mathbf{n}+\mathbf{\mu}_{x},\mathbf{\mu}_{y}}\hat{U}^{{\gamma\delta}^{\dagger}}_{\mathbf{n}+\mathbf{\mu}_{y},\mathbf{\mu}_{x}}\hat{U}^{{\delta\alpha}^{\dagger}}_{\mathbf{n},\mathbf{\mu}_{y}}$ is the trace over the two fundamental colors of the ordered product of link operators around an elementary square. Following the strong-coupling regime of Ref.~\cite{Cataldi:2025cyo}, we
independently set $g_E/w=50$, $g_B/w=1$, and
$m/w=18.75$, where $w=1/(2a)$ is the hopping energy. We set the
mass cost $2m$ equal to the electric energy $3g_E/4$ released when one
string link changes from $j=\tfrac12$ to $j=0$, giving the leading
SU$(2)$ resonance $m=3g_E/8$~\cite{Liu:2024lut,Cochran:2024rwe,Xu:2025abo}. We place two static fundamental SU$(2)$ charges at opposite
corners of each lattice and connect them by a shortest
$j=\tfrac12$ string, as shown in Fig.~\ref{fig:initial-flux-patches}. Site occupation
counts only dynamical fermions: initially, even sites are empty and odd
sites doubly occupied. A hop changes the occupations of a neighboring (even, odd) pair from $(0,2)$ to $(1,1)$ and costs $2m$.  Reported evolution times will be
in units of $1/w$. 

\textit{Physical sectors and initial states.--}
We place two static fundamental SU$(2)$ color charges
($j_b=\tfrac12$) at the two marked corners, modifying
Gauss's law at these sites to account for their color
charges~\cite{Zohar:2014qma,Cataldi:2025cyo}. Both systems have zero net dynamical baryon number ($B=0$) relative to the staggered vacuum: at half filling, $N_f=4$ and $6$ dynamical fermions give physical sectors of dimension 54 and 977 for the one and two plaquettes, respectively.  The flux between the static charges can follow several paths, with
two shortest paths on one plaquette and three on two plaquettes.
The initial state $\ket{\psi_0}$ occupies only the path shown in
Fig.~\ref{fig:initial-flux-patches}.

\textit{Gauge-invariant observables.--}
We define seven gauge-invariant observables for the
one- and two-plaquette lattices, with
$(N_s,N_\ell)=(4,4)$ and $(6,7)$, respectively. We denote expectations in $\ket{\psi(t)}=e^{-iHt}\ket{\psi_0}$ by
$\langle\cdot\rangle_t$, where $\ket{\psi(t)}$ and $\ket{\psi_0}$ are the evolved state at time $t$
and the initial gauge invariant string state, respectively.

\textit{a. Endpoint screening.--} 
To distinguish string rerouting from screening by dynamical matter,
we propose to measure the following observables
(see Appendix~\ref{app:local-screening}):
\begingroup
\setlength{\abovedisplayskip}{4pt}
\setlength{\abovedisplayshortskip}{4pt}
\setlength{\belowdisplayskip}{4pt}
\setlength{\belowdisplayshortskip}{4pt}
\bea
&&S_{\rm end}(t)=\frac{1}{2}\langle P_A+P_B\rangle_t, \nn \\
&& p_{\rm scr,0}(t)=\langle P_A P_B
   \prod_{\ell=1}^{N_\ell}\Pi_\ell^{(j=0)}\rangle_t .
\eea
\endgroup
Here $\Pi_\ell^{(j)}$ projects link $\ell$ onto the electric-flux
sector with SU$(2)$ representation $j$.  The product runs over
\emph{all} links,
not just a path connecting the static sources $A$ and $B$.
At either endpoint $v=A,B$, the projector $P_v$ tests whether the
dynamical matter and the static source form a local color singlet:
$P_v=\tfrac14\Pi_v^{(1)}-\mathbf Q_v\!\cdot\!\mathbf B_v$, and 
$\Pi_v^{(1)}=\hat n_v(2-\hat n_v)$.
Here $\mathbf Q_v$ and $\mathbf B_v$ are the SU$(2)$ color generators
of the dynamical matter and the static source, respectively.
The occupation $\hat n_v$ counts only dynamical fermions at $v$;
for occupations $0,1,2$, the site projector $\Pi_v^{(1)}$ gives
$0,1,0$, selecting single occupancy. For a local singlet, it is the
combined color charge $\mathbf Q_v+\mathbf B_v$ that vanishes:
the projector $P_v$ gives one for a singlet and zero otherwise.
Thus $\langle P_v\rangle_t$ is the probability of screening at $v$, and $S_{\rm end}$ averages the two endpoint probabilities.  Screening both static charges does not by itself imply that the gauge field carries no flux: a closed flux loop can remain. The link projectors exclude such configurations. Thus $p_{\rm scr,0}(t)$ measures the joint probability that both endpoints are screened and no electric flux remains anywhere on the lattice.

\textit{b. String and flux.--} We also measure~\cite{Cataldi:2025cyo}
\begingroup
\setlength{\abovedisplayskip}{4pt}
\setlength{\abovedisplayshortskip}{4pt}
\setlength{\belowdisplayskip}{4pt}
\setlength{\belowdisplayshortskip}{4pt}
\bea
&&P_{\rm init}(t)=|\langle\psi_0|\psi(t)\rangle|^2,\quad
P_{\rm str}(t)=\sum_{s\in\mathcal S}|\langle s|\psi(t)\rangle|^2,\nn \\
&& C(t)=\frac{1}{N_\ell}\sum_\ell\langle\hat E_\ell^2\rangle_t .
\eea 
\endgroup
Here $\ket{s}$ is the normalized gauge-invariant state for
string $s$. $P_{\rm init}$ measures survival of the prepared string, whereas
$\mathcal S$ includes all shortest strings with the initial matter
occupations (two paths for one plaquette, three for two). Rerouting
alone can therefore reduce $P_{\rm init}$ without reducing $P_{\rm str}$-- the probability that the system occupies any shortest flux path connecting the two static charges, with the dynamical matter still in its initial occupation pattern.
$C$ measures the mean electric Casimir per link, with eigenvalue
$j_\ell(j_\ell+1)$ on link $\ell$.

\textit{c. Dynamical matter.--} With $\Pi_{\mathbf n}^{(r)}$ the projector
onto $r$ dynamical fermions at site $\mathbf n=(n_x,n_y)$, we use~\cite{Cataldi:2025cyo}:
\begingroup
\setlength{\abovedisplayskip}{4pt}
\setlength{\abovedisplayshortskip}{4pt}
\setlength{\belowdisplayskip}{4pt}
\setlength{\belowdisplayshortskip}{4pt}
\begin{align}
p_{\rm mes}(t)&=\frac{1}{N_s}\sum_{\mathbf n}
                     \langle\Pi_{\mathbf n}^{(1)}\rangle_t,\nn \\
p_{\rm bar}(t)&=\frac{1}{2N_s}\sum_{\mathbf n}
 \left[1+(-1)^{n_x+n_y}
 \langle\Pi_{\mathbf n}^{(2)}-\Pi_{\mathbf n}^{(0)}\rangle_t\right].
\end{align}
\endgroup
$p_{\rm mes}$ is the singly occupied site fraction; $p_{\rm bar}$
measures particles on initially empty even sites and holes
 (representing antiquarks) on initially full odd sites.

\textit{Krylov evolution and validation.--}
To capture the evolution of the initial string $\ket{\psi_0}$, we
construct the Krylov basis  on a classical computer. Starting with
$\ket{\psi_0}$, we repeatedly apply $H$ to the newest basis vector
and reorthogonalize and normalize the result~\cite{Krylov1992}.
The resulting matrix $Q_K$ has $K$ orthonormal columns spanning
$\{\ket{\psi_0},H\ket{\psi_0},\ldots,H^{K-1}\ket{\psi_0}\}$.
This space contains the first $K$ terms in the time expansion of
$e^{-itH}\ket{\psi_0}$; its vectors represent superpositions of
gauge-invariant configurations, not selected flux paths.
 We compute $H_K=Q_K^\dagger H Q_K$ and $O_K=Q_K^\dagger OQ_K$
classically. We choose $\ket{\psi_0}$ as the first column of $Q_K$
and encode its coordinate vector $e_0=(1,0,\ldots,0)^T$ as the
all-zero qubit state. For each target time, the quantum processor
starts from this state, executes a circuit synthesized for
$e^{-itH_K}$, and measures the encoded observables. It neither
constructs nor stores the full-sector basis vectors.  Direct synthesis
avoids Trotter error but still requires separate checks of the
Krylov reduction and circuit synthesis.

We designed the search for the smallest acceptable $K$ and specified
its accuracy criteria. GPT-6.2 Astra (OpenAI)~\cite{OpenAI:Codex}
and Claude Fable 5.2 (Anthropic)~\cite{anthropic_claude_2026}
assisted in implementing the search, testing candidate circuits,
and developing the validation code.  We test $K$ in ascending order
and accept the first candidate for which the reconstructed state
$Q_K e^{-itH_K}e_0$ has squared overlap at least $0.999$ with
$e^{-itH}\ket{\psi_0}$.  For both lattices, we verify that the selected $K$ satisfies the overlap criterion and against exact evolution in the full 54 and 977-state sectors,
the noiseless circuits satisfy within an absolute-error bound of
$10^{-2}$ for the observables. For one plaquette, we check both criteria on a validation grid through the target time ($\Delta t=0.01$, not a Trotter step); for two plaquettes, we check them at the target time $t=0.25,\cdots, 0.85$. At $t=(0.25,0.45,0.65,0.85)$, these criteria select $K=(6,6,9,9)$ for one
and $(8,12,24,32)$  for two plaquettes. The search allowed Krylov dimensions up to $K=24$ for one plaquette
and $K=320$ for two.  Encoding the $K$ basis labels requires $\lceil\log_2 K\rceil$ qubits,
reducing the register from 6 to 3--4 qubits for one plaquette and
from 10 to 3--5 qubits for two plaquettes. We isolate synthesis error by comparing the
noiseless compiled circuit with ideal reduced-space evolution.

\begin{figure}[t]
    \centering

    \includegraphics[height=3.5cm,width=0.5\columnwidth]{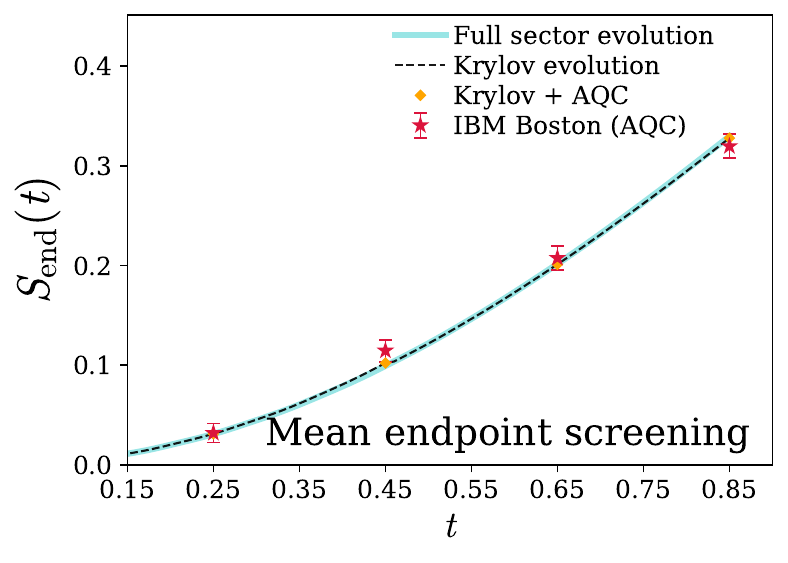}%
    \hfill
    \includegraphics[height=3.5cm,width=0.5\columnwidth]{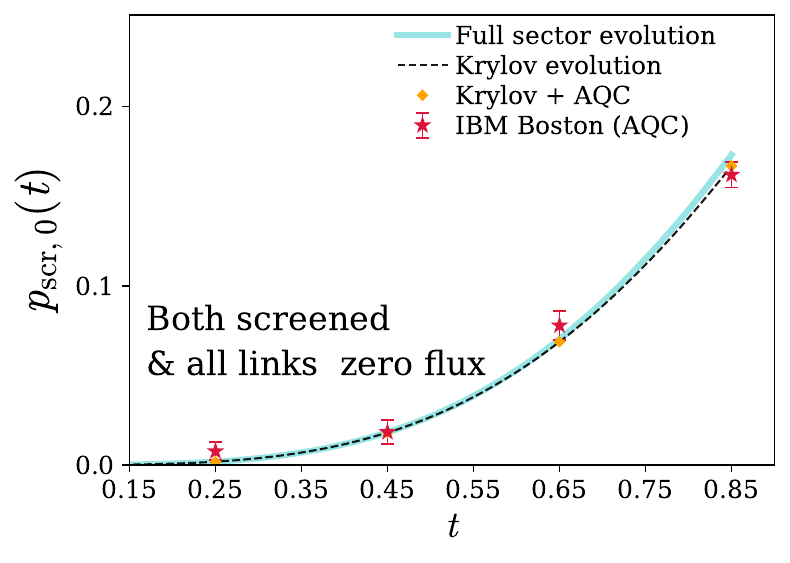}
    \par\vspace{-2mm}

    \includegraphics[height=3.5cm,width=0.5\columnwidth]{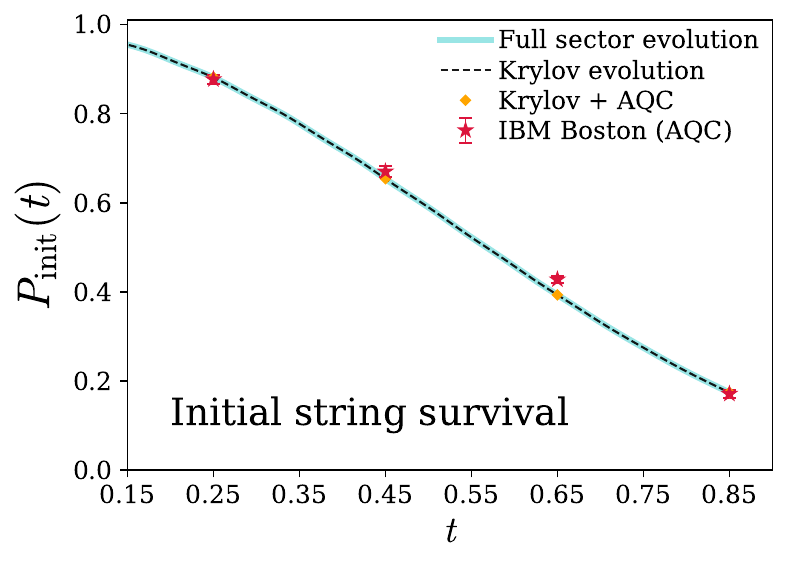}%
    \hfill
    \includegraphics[height=3.5cm,width=0.5\columnwidth]{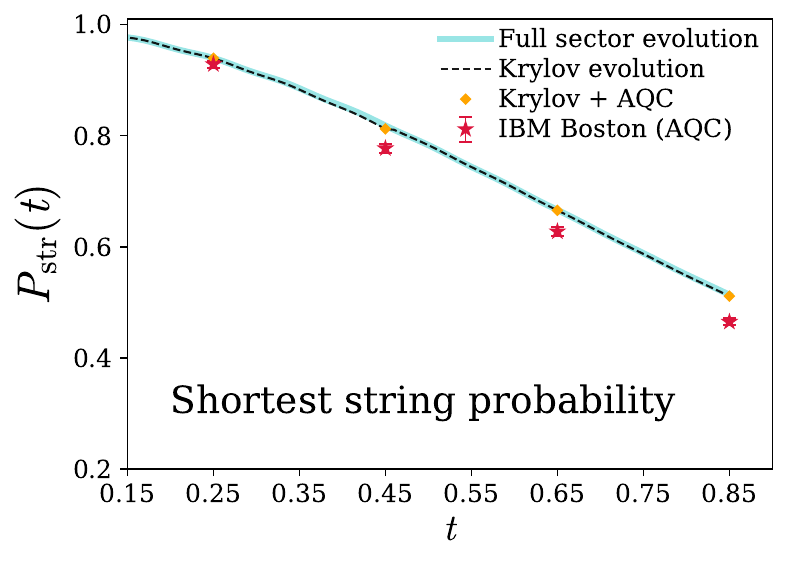}
    \par\vspace{-2mm}

    \includegraphics[height=3.5cm,width=0.5\columnwidth]{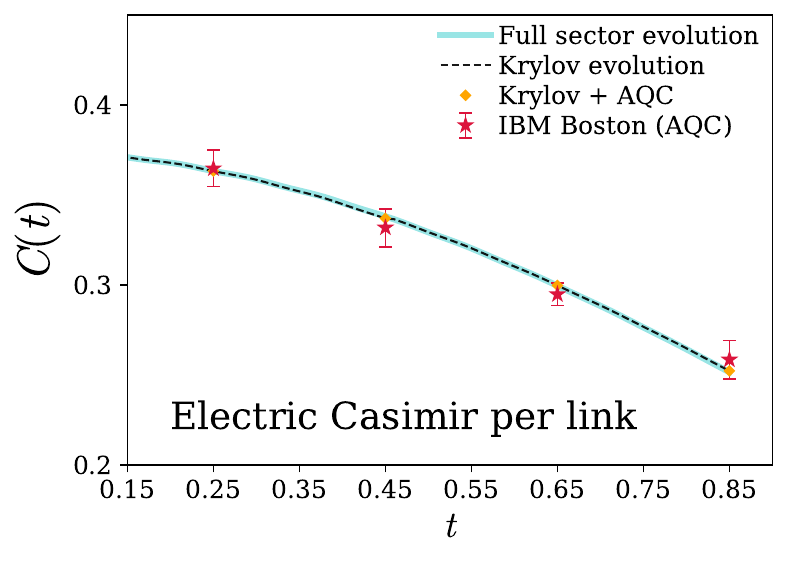}%
    \hfill
    \includegraphics[height=3.5cm,width=0.5\columnwidth]{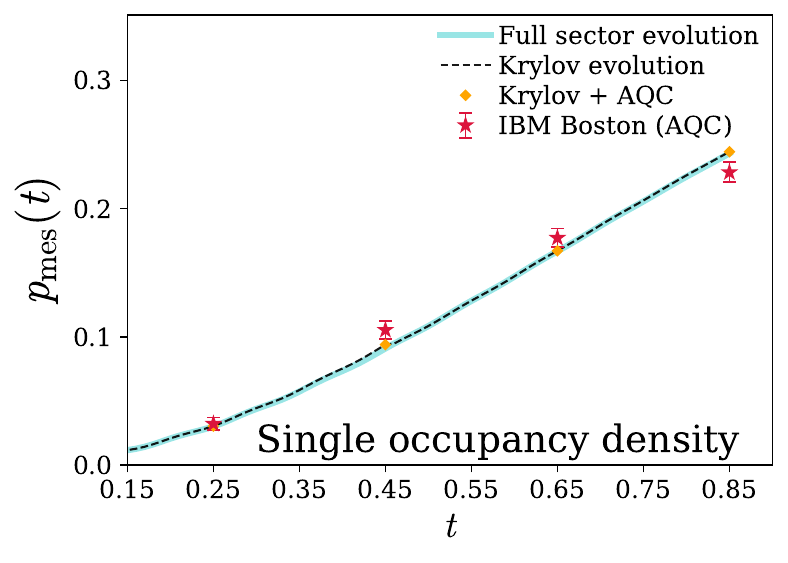}
    \par\vspace{-2mm}

    \includegraphics[height=3.5cm,width=0.5\columnwidth]{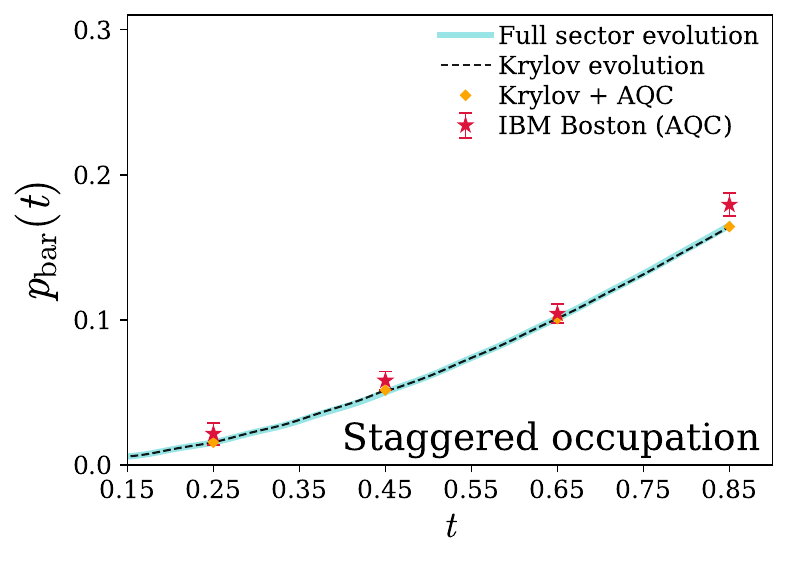}
    \par\vspace{-2mm}

    \caption{Real-time evolution of gauge-invariant observables
    in the one-plaquette SU$(2)$ system with dynamical matter.
    Results from exact evolution in the full physical sector,
    Krylov-space evolution, and approximate quantum compilation
    (AQC) are compared with measurements on the IBM Boston (Heron r3)
    quantum processor.}
    \label{fig:one-plaquette-results}
    \vspace{-3mm}
\end{figure}

\begin{figure}[t]
    \centering
    \includegraphics[height=3.5cm,width=0.5\columnwidth]{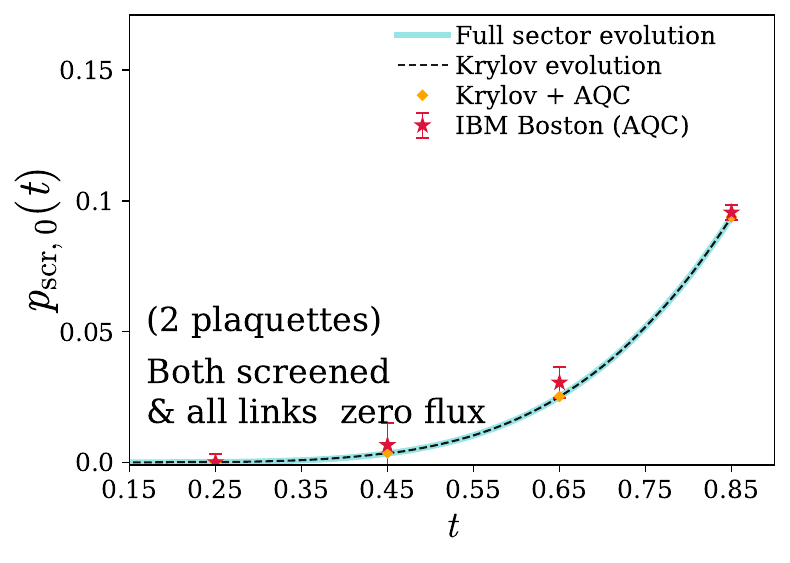}%
    \hfill
    \includegraphics[height=3.5cm,width=0.5\columnwidth]{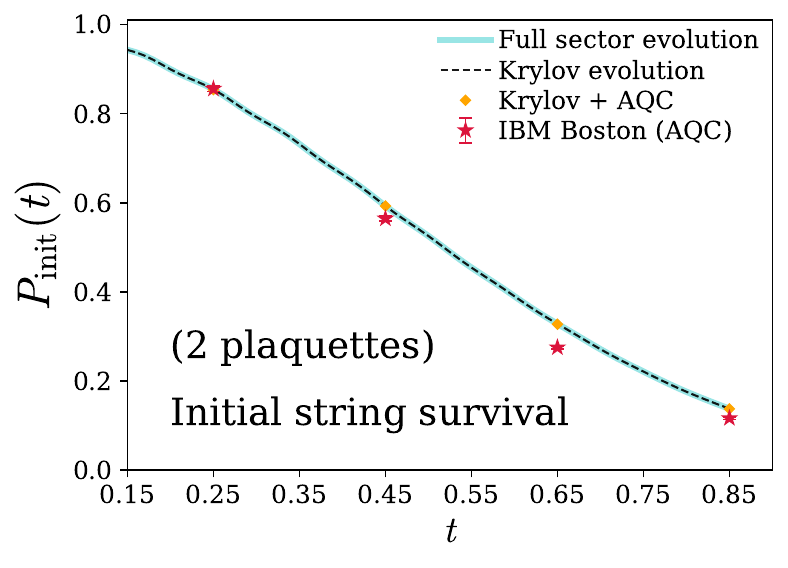}

    \vspace{-2mm}
    \caption{Real-time evolution of the joint probability of screening
    both static charges with vanishing flux on all links (left) and initial string survival probability (right) in the two-plaquette SU$(2)$ system .}
    \label{fig:two-plaquette-results}
    \vspace{-3mm}
\end{figure}

\textit{Circuit synthesis and measurement.--}
At each time, we compile $e^{-itH_K}\oplus I$ as a single unitary,
with the identity acting only on unused qubit labels. We compare
approximate quantum compilation (AQC) with a non-AQC baseline that
uses Qiskit's standard synthesis into $\gate{R_z}$, $\gate{\sqrt{X}}$,
$\gate{X}$, and $\gate{CX}$ gates at optimization level~3, without
approximate synthesis~\cite{Javadi-Abhari:2024kbf}. In the AI-assisted
search, we vary the connectivity and depth of the entangling network
and the initialization seed; Qiskit's AQC routine fits the gate
parameters to the same target unitary. To test each candidate, we apply it to the all-zero register encoding
$\ket{\psi_0}$, map assigned-label amplitudes back to the physical basis
without rescaling, and separately check leakage by summing the
probabilities of unused labels. We require squared overlap $\geq0.999$ with the exact evolved state
and separately bound observable errors and population on unused
labels. 

\textit{Real-time string dynamics on IBM Boston.--}
Real-time evolution on IBM hardware is particularly challenging because
each fermion hop changes the flux on the traversed link, while
distinguishing string breaking from flux rerouting requires measuring
the joint probability of screening both charges with zero flux on
every link. On IBM, we address four sources of experimental error without
encoding the circuit in a logical error-correcting
code~\cite{kivlichan2020improved,lee2021even}. We use state-of-the-art error
suppression and mitigation techniques~\cite{Kim-error-mitigation,
kim2023evidence,charles2305simulating,Chowdhury:2023vbk,
choi2026quantum,chowdhury2026quantum,chowdhury2026quantum-GN}.
For readout, Twirled Readout Error Extinction (TREX) randomizes
bit flips immediately before measurement and reverses those flips in the recorded outcomes. Ten calibration samples characterize the remaining attenuation of the measured Pauli expectations \cite{Berg:2020ibi}. During eligible idle intervals we apply the dynamical-decoupling sequence $\left(\frac{\tau}{8},\; \gate{X},\; \frac{\tau}{4},\; \gate{Y},\; \frac{\tau}{4},\; \gate{X},\; \frac{\tau}{4},\; \gate{Y},\; \frac{\tau}{8}\right)$, where $\gate{X}$ and $\gate{Y}$ denote an $\gate{XGate}$ and $\gate{YGate}$, respectively, and $\tau$ represents the total idling duration excluding the execution time of the $\gate{XGate}$ and $\gate{YGate}$ pulses. By alternating $\gate{X}$ and $\gate{Y}$ pulses, the sequence suppresses both phase and bit-flip errors accumulated while a qubit idles during gates elsewhere in the circuit~\cite{viola1999dynamical,ezzell2022dynamical, niu2022effects}.

We treat errors during entangling gates separately from errors during
idling. For each circuit we generate ten Pauli-twirled instances:
a random two-qubit Pauli is applied before a \gate{CZ} gate and its
compensating Pauli after it. Each instance implements the same ideal
operation, but averaging over instances reduces coherent accumulation
of gate errors~\cite{bennett1996purification,wallman2016noise,
cai2019constructing,Chowdhury:2024glc,Chowdhury:2025loy}. We use Zero-Noise Extrapolation (ZNE), an error mitigation strategy that approximates noise-free expectation values by extrapolating data from measurements taken at systematically scaled noise levels \cite{Temme-error-mitigation, Li-error-mitigation, giurgica2020digital}. We utilize local unitary gate folding \cite{giurgica2020digital} specifically for two-qubit \gate{CZ} gates, as their error rates are empirically an order of magnitude higher than those of single-qubit gates. We achieve noise amplification by folding the \gate{CZ} operations with scaling factors of 1 (noiseless baseline), 3 (single fold), and 5 (double fold), thereby increasing the effective noise while preserving the circuit's logical identity.  By measuring the expectation values at multiple noise levels, we can characterize their dependence on noise and extrapolate the results to the zero-noise limit, thereby estimating the expectation values of the ideal noiseless circuit.

To evaluate the expectation value of an observable decomposed into a sum of Pauli strings, the constituent terms are partitioned into qubit-wise commuting (QWC) groups, where two Pauli operators are QWC if they act with the same non-identity Pauli operator or the identity on every qubit. All Pauli terms within a single QWC group can be measured simultaneously using a single post-rotation basis-change circuit, reducing the number of distinct measurement settings required on quantum hardware. In particular, for the observable $P_{{\rm scr},0}$ of the two-plaquette system, the operator structure varies across evolution times $t = 0.25, 0.45, 0.65,$ and $0.85$, yielding $14, 41, 122,$ and $122$ QWC groups, respectively. Because each QWC group requires a dedicated measurement basis change and separate circuit executions, combining this grouping with error mitigation substantially amplifies the workload: using $10$ Pauli twirling random samples and ZNE with folding factors of $1, 3,$ and $5$ requires $420, 1230, 3660,$ and $3660$ circuit execution repetitions at $t = 0.25, 0.45, 0.65,$ and $0.85$, respectively. Consequently, this rapid growth in QWC groups and circuit repetitions markedly increases the total QPU runtime required at later evolution times.

In our AI-assisted AQC, the search selects shorter entangling circuits subject to checks on the state and physical observables. A gate removed from the evolution is removed on every repetition, without dropping a term from the observable. AQC reduces
the logical \gate{CX} count from 95 to 65 and from 423 to 260, respectively.
To determine the actual hardware cost, we route each AQC/non-AQC pair
onto the same connected path of IBM Kingston qubits and count native
\gate{CZ} gates in the compiled measurement circuits. The counts fall from
206 to 65 for one plaquette and from 957 to 260 for two: every evolved
shot uses 141 and 697 fewer entangling gates, respectively, without
dropping a measurement setting. Across all four times, the native \gate{CZ}
reduction is $61$--$73\%$ (Appendix,
Table~\ref{tab:sm-synthesis-cost}). We assess accuracy independently of gate count by comparing the device results with noiseless AQC and non-AQC predictions and with exact full-sector evolution, and we use these comparisons to set up the large-scale AQC run on IBM Boston. 
 Appendix~\ref{App:circuit} shows circuit statistics used in the experiments on IBM Boston and also one-plaquette and two-plaquette circuits before
Qiskit transpilation for $t=0.25,\cdots, 0.85$.

To interpret the IBM Boston result, we distinguish three comparisons.
Exact evolution in the full physical sectors tests the
Krylov approximation for one and two plaquettes, respectively as shown in Figs.~\ref{fig:one-plaquette-results} and~\ref{fig:two-plaquette-results}. 
Noiseless AQC and non-AQC calculations then test the effect of
circuit synthesis on the \emph{same observable}. Comparison
with the noiseless prediction for the circuit actually executed
isolates the remaining experimental discrepancy. At $t=0.85$, the measured $p_{\rm scr,0}$ decreases from
$0.162(7)$ for one plaquette to $0.096(3)$ for two.
Full-sector calculations show that on two plaquettes,
simultaneous screening is less probable, and $23.5\%$
of doubly screened configurations retain flux, predominantly
on the middle link of the initial string, providing deep
insight into string breaking and flux dynamics observed on IBM.

\textit{Conclusion.--}  We have realized $2+1$D SU$(2)$ gauge dynamics with
dynamical fermions on superconducting qubits for one- and
two-plaquette lattices. We access a physical channel that is particularly challenging to realize on hardware and is absent in pure gauge theory: the screening of fundamental color sources by dynamical fermions, a process that gluons alone cannot mediate. The decrease in electric energy per link tracks the release
of stored flux; the joint probability that both sources are screened
and every link carries zero flux measures the weight of the
broken-string sector. On one plaquette through $t=0.85$, this
probability changes by less than $5.6\times10^{-5}$ upon including
$j=1$ and by less than $2.6\times10^{-8}$ upon further including
$j=\tfrac32$, demonstrating its insensitivity to  higher-flux
sectors over this interval.

The key algorithmic step is to compile the evolution relevant to the
initial string rather than implement the full local circuit. Our
AI-assisted search combines Krylov reduction with approximate
compilation, validated against exact evolution in the 54 and
977-state sectors. At $t=0.85$ on two plaquettes, approximate
compilation reduces the matched IBM Kingston circuit from 957 to 260
native \gate{CZ} gates per evolved measurement shot, a $73\%$
reduction. On future fault-tolerant processors, the same physical benchmark can
test whether gauge constraints aid error detection while reducing
logical circuit cost. This work marks a significant step toward QC of $2+1$D SU$(3)$ gauge theory and ultimately $3+1$D QCD on quantum hardware, as rising classical costs limit accessible system sizes and evolution times.

\vspace*{0.5cm}
\section*{Acknowledgement}
We thank Talal Chowdhury for useful discussions. This research is supported by the U.S. DOE Genesis Mission Phase I Award Number DE-SC0026746. J.A.G.F is supported by the Graduate Fellowships in
Quantum Computing by Collaboration Funding from the New Mexico Consortium. R.S.S. is also supported by the NSF CAREER Award Number (FAIN): 2541836 and the Laboratory Directed Research and Development (LDRD No. $23-051$) of BNL and RIKEN-BNL Research Center. 
This research used quantum computing resources of the Oak Ridge Leadership Computing Facility, which is a DOE Office of Science User Facility supported under Contract DE-AC05-00OR22725.
This research used resources of the National Energy Research Scientific Computing Center (NERSC), a Department of Energy Office of Science User Facility under Contract No. DE-AC02-05CH11231 using NERSC award DDR-ERCAP0037352.

\section*{AI Use Disclosure}
GPT-6.2 Astra (OpenAI)~\cite{OpenAI:Codex} assisted with code
implementation, computational searches, validation tests, and
manuscript preparation. Claude Fable 5.2 (Anthropic)~
\cite{anthropic_claude_2026} was used to independently cross-check
each GPT-assisted calculation. The authors reviewed the code,
verified the reported results, and take responsibility for
the work.

\bibliography{References.bib}

@article{Chowdhury:2024glc,
    author = "Chowdhury, Talal Ahmed and Yu, Kwangmin and Asaduzzaman, Muhammad and Sufian, Raza Sabbir",
    title = "{Capturing the Page curve and entanglement dynamics of black holes in quantum computers}",
    eprint = "2412.15180",
    archivePrefix = "arXiv",
    primaryClass = "quant-ph",
    doi = "10.1016/j.nuclphysb.2025.117112",
    journal = "Nucl. Phys. B",
    volume = "1019",
    pages = "117112",
    year = "2025"
}

@article{Chowdhury:2025loy,
    author = "Chowdhury, Talal Ahmed and Yu, Kwangmin and Sufian, Raza Sabbir",
    title = "{Probing entanglement dynamics in the SYK model using quantum computers}",
    eprint = "2503.18580",
    archivePrefix = "arXiv",
    primaryClass = "quant-ph",
    doi = "10.1016/j.rinp.2025.108526",
    journal = "Results Phys.",
    volume = "79",
    pages = "108526",
    year = "2025"
}

@article{Chowdhury:2023vbk,
    author = "Chowdhury, Talal Ahmed and Yu, Kwangmin and Shamim, Mahmud Ashraf and Kabir, M. L. and Sufian, Raza Sabbir",
    title = "{Enhancing quantum utility: Simulating large-scale quantum spin chains on superconducting quantum computers}",
    eprint = "2312.12427",
    archivePrefix = "arXiv",
    primaryClass = "quant-ph",
    doi = "10.1103/PhysRevResearch.6.033107",
    journal = "Phys. Rev. Res.",
    volume = "6",
    number = "3",
    pages = "033107",
    year = "2024"
}

@article{Jha:2026luy,
    author = "Jha, Raghav G. and Taher, Jaber I. and Bakalov, Bojko N. and Kemper, Alexander F.",
    title = "{$3+1$D $SU(2)$ Yang--Mills lattice gauge theory with tree tensor networks --- gauge observables, entanglement, and magic}",
    eprint = "2612.04479",
    archivePrefix = "arXiv",
    primaryClass = "quant-ph",
    month = "12",
    year = "2026"
}

@article{Berg:2020ibi,
    author = "Berg, Ewout van den and Minev, Zlatko K. and Temme, Kristan",
    title = "{Model-free readout-error mitigation for quantum expectation values}",
    eprint = "2012.09738",
    archivePrefix = "arXiv",
    primaryClass = "quant-ph",
    doi = "10.1103/PhysRevA.105.032620",
    journal = "Phys. Rev. A",
    volume = "105",
    number = "3",
    pages = "032620",
    year = "2022"
}

@article{Liegener:2026gtl,
    author = "Liegener, K. and others",
    title = "{Observation of string breaking in a minimal $2+1$D non-Abelian lattice gauge theory with dynamical matter on a fluxonium quantum computer}",
    eprint = "2612.15713",
    archivePrefix = "arXiv",
    primaryClass = "hep-lat",
    month = "12",
    year = "2026"
}

@misc{anthropic_claude_2026,
  author       = {{Anthropic}},
  title        = {Claude {Fable} 5.2 [Large language model]},
  year         = {2026},
  howpublished = {\url{https://www.anthropic.com/claude-fable-and-mythos-5-2}}
}

@misc{OpenAI:Codex,
  author = {{OpenAI}},
  title  = {GPT-6.2 Astra: A reasoning model for coding, computer use, and document editing},
  year   = {2026},
  url    = {https://developers.openai.com/api/docs/models/gpt-6.2-astra}
}

@article{Susskind:1976jm,
    author = "Susskind, Leonard",
    title = "{Lattice Fermions}",
    reportNumber = "PTENS-76-1",
    doi = "10.1103/PhysRevD.16.3031",
    journal = "Phys. Rev. D",
    volume = "16",
    pages = "3031--3039",
    year = "1977"
}

@article{Gustafson:2022xdt,
    author = "Gustafson, Erik J. and Lamm, Henry and Lovelace, Felicity and Musk, Damian",
    title = "{Primitive quantum gates for an SU(2) discrete subgroup: Binary tetrahedral}",
    eprint = "2208.12309",
    archivePrefix = "arXiv",
    primaryClass = "quant-ph",
    reportNumber = "FERMILAB-PUB-22-583-SQMS-T",
    doi = "10.1103/PhysRevD.106.114501",
    journal = "Phys. Rev. D",
    volume = "106",
    number = "11",
    pages = "114501",
    year = "2022"
}

@article{Zache:2023dko,
    author = "Zache, Torsten V. and Gonz{\'a}lez-Cuadra, Daniel and Zoller, Peter",
    title = "{Quantum and Classical Spin-Network Algorithms for q-Deformed Kogut-Susskind Gauge Theories}",
    eprint = "2304.02527",
    archivePrefix = "arXiv",
    primaryClass = "quant-ph",
    doi = "10.1103/PhysRevLett.131.171902",
    journal = "Phys. Rev. Lett.",
    volume = "131",
    number = "17",
    pages = "171902",
    year = "2023"
}

@article{Haase:2020kaj,
    author = "Haase, Jan F. and Dellantonio, Luca and Celi, Alessio and Paulson, Danny and Kan, Angus and Jansen, Karl and Muschik, Christine A.",
    title = "{A resource efficient approach for quantum and classical simulations of gauge theories in particle physics}",
    eprint = "2006.14160",
    archivePrefix = "arXiv",
    primaryClass = "quant-ph",
    reportNumber = "DESY-20-146",
    doi = "10.22331/q-2021-02-04-393",
    journal = "Quantum",
    volume = "5",
    pages = "393",
    year = "2021"
}

@article{Alexandru:2023qzd,
    author = "Alexandru, Andrei and Bedaque, Paulo F. and Carosso, Andrea and Cervia, Michael J. and Murairi, Edison M. and Sheng, Andy",
    title = "{Fuzzy gauge theory for quantum computers}",
    eprint = "2308.05253",
    archivePrefix = "arXiv",
    primaryClass = "hep-lat",
    doi = "10.1103/PhysRevD.109.094502",
    journal = "Phys. Rev. D",
    volume = "109",
    number = "9",
    pages = "094502",
    year = "2024"
}

@article{Zohar:2014qma,
    author = "Zohar, Erez and Burrello, Michele",
    title = "{Formulation of lattice gauge theories for quantum simulations}",
    eprint = "1409.3085",
    archivePrefix = "arXiv",
    primaryClass = "quant-ph",
    doi = "10.1103/PhysRevD.91.054506",
    journal = "Phys. Rev. D",
    volume = "91",
    number = "5",
    pages = "054506",
    year = "2015"
}

@article{Kuhn:2015zqa,
    author = {K{\"u}hn, Stefan and Zohar, Erez and Cirac, J. Ignacio and Ba{\~n}uls, Mari Carmen},
    title = "{Non-Abelian string breaking phenomena with Matrix Product States}",
    eprint = "1505.04441",
    archivePrefix = "arXiv",
    primaryClass = "hep-lat",
    doi = "10.1007/JHEP07(2015)130",
    journal = "JHEP",
    volume = "07",
    pages = "130",
    year = "2015"
}

@article{Markov:2008bjh,
    author = "Markov, Igor L. and Shi, Yaoyun",
    title = "{Simulating Quantum Computation by Contracting Tensor Networks}",
    eprint = "quant-ph/0511069",
    archivePrefix = "arXiv",
    doi = "10.1137/050644756",
    journal = "SIAM J. Comput.",
    volume = "38",
    number = "3",
    pages = "963--981",
    year = "2008"
}

@article{Vidal:2003pmm,
    author = "Vidal, Guifr{\'e}",
    title = "{Efficient Classical Simulation of Slightly Entangled Quantum Computations}",
    eprint = "quant-ph/0301063",
    archivePrefix = "arXiv",
    doi = "10.1103/PhysRevLett.91.147902",
    journal = "Phys. Rev. Lett.",
    volume = "91",
    number = "14",
    pages = "147902",
    year = "2003"
}

@article{Casher:1978wy,
    author = "Casher, A. and Neuberger, H. and Nussinov, S.",
    title = "{Chromoelectric Flux Tube Model of Particle Production}",
    reportNumber = "TAUP-694-78",
    doi = "10.1103/PhysRevD.20.179",
    journal = "Phys. Rev. D",
    volume = "20",
    pages = "179--188",
    year = "1979"
}

@article{Andersson:1983ia,
    author = "Andersson, Bo and Gustafson, G. and Ingelman, G. and Sjostrand, T.",
    title = "{Parton Fragmentation and String Dynamics}",
    reportNumber = "LU-TP-83-10",
    doi = "10.1016/0370-1573(83)90080-7",
    journal = "Phys. Rept.",
    volume = "97",
    pages = "31--145",
    year = "1983"
}

@article{Aoki:2006we,
    author = "Aoki, Y. and Endrodi, G. and Fodor, Z. and Katz, S. D. and Szabo, K. K.",
    title = "{The Order of the quantum chromodynamics transition predicted by the standard model of particle physics}",
    eprint = "hep-lat/0611014",
    archivePrefix = "arXiv",
    doi = "10.1038/nature05120",
    journal = "Nature",
    volume = "443",
    pages = "675--678",
    year = "2006"
}

@article{Boyanovsky:2006bf,
    author = "Boyanovsky, D. and de Vega, H. J. and Schwarz, D. J.",
    title = "{Phase transitions in the early and the present universe}",
    eprint = "hep-ph/0602002",
    archivePrefix = "arXiv",
    doi = "10.1146/annurev.nucl.56.080805.140539",
    journal = "Ann. Rev. Nucl. Part. Sci.",
    volume = "56",
    pages = "441--500",
    year = "2006"
}

@article{Tian:2025mbv,
    author = "Tian, Yizhuo and Srivatsa, N. S. and Xu, Kaidi and Osborne, Jesse J. and Borla, Umberto and Halimeh, Jad C.",
    title = "{Role of Plaquette Term in Genuine $2+1$D String Dynamics on Quantum Simulators}",
    eprint = "2508.05736",
    archivePrefix = "arXiv",
    primaryClass = "quant-ph",
    month = "8",
    year = "2025"
}

@article{Kogut:1974ag,
    author = "Kogut, John B. and Susskind, Leonard",
    title = "{Hamiltonian Formulation of Wilson's Lattice Gauge Theories}",
    reportNumber = "Print-74-1186 (CORNELL)",
    doi = "10.1103/PhysRevD.11.395",
    journal = "Phys. Rev. D",
    volume = "11",
    pages = "395--408",
    year = "1975"
}

@article{Krylov1992,
author = {Saad, Y.},
title = {Analysis of Some Krylov Subspace Approximations to the Matrix Exponential Operator},
journal = {SIAM Journal on Numerical Analysis},
volume = {29},
number = {1},
pages = {209-228},
year = {1992},
doi = {10.1137/0729014},

URL = { 
    
        https://doi.org/10.1137/0729014
    
    

},
eprint = { 
    
        https://doi.org/10.1137/0729014
    }
}

@article{Javadi-Abhari:2024kbf,
    author = "Javadi-Abhari, Ali and others",
    title = "{Quantum computing with Qiskit}",
    eprint = "2405.08810",
    archivePrefix = "arXiv",
    primaryClass = "quant-ph",
    month = "5",
    year = "2024"
}

@article{Xu:2026ibi,
    author = "Xu, Kaidi and Borla, Umberto and Hemery, Kevin and Joshi, Rohan and Dreyer, Henrik and Rinaldi, Enrico and Halimeh, Jad C.",
    title = "{Observation of glueball excitations and string breaking in a $2+1$D $\mathbb{Z}_2$ lattice gauge theory on a trapped-ion quantum computer}",
    eprint = "2604.07435",
    archivePrefix = "arXiv",
    primaryClass = "hep-lat",
    month = "4",
    year = "2026"
}

@article{Ale:2025sxz,
    author = "Ale, Victor and Rainaldi, Tommaso and Rico, Enrique and Ringer, Felix and Siopsis, George",
    title = "{Simulating quantum electrodynamics in 2+1 dimensions with qubits and qumodes}",
    eprint = "2511.14506",
    archivePrefix = "arXiv",
    primaryClass = "quant-ph",
    doi = "10.1007/JHEP04(2026)122",
    journal = "JHEP",
    volume = "04",
    pages = "122",
    year = "2026"
}

@article{Klco:2019evd,
    author = "Klco, Natalie and Stryker, Jesse R. and Savage, Martin J.",
    title = "{SU(2) non-Abelian gauge field theory in one dimension on digital quantum computers}",
    eprint = "1908.06935",
    archivePrefix = "arXiv",
    primaryClass = "quant-ph",
    reportNumber = "INT-PUB-19-033",
    doi = "10.1103/PhysRevD.101.074512",
    journal = "Phys. Rev. D",
    volume = "101",
    number = "7",
    pages = "074512",
    year = "2020"
}

@article{Paulson:2020zjd,
    author = "Paulson, Danny and others",
    title = "{Simulating 2D Effects in Lattice Gauge Theories on a Quantum Computer}",
    eprint = "2008.09252",
    archivePrefix = "arXiv",
    primaryClass = "quant-ph",
    doi = "10.1103/PRXQuantum.2.030334",
    journal = "PRX Quantum",
    volume = "2",
    number = "3",
    pages = "030334",
    year = "2021"
}

@article{Ciavarella:2021nmj,
    author = "Ciavarella, Anthony and Klco, Natalie and Savage, Martin J.",
    title = "{Trailhead for quantum simulation of SU(3) Yang-Mills lattice gauge theory in the local multiplet basis}",
    eprint = "2101.10227",
    archivePrefix = "arXiv",
    primaryClass = "quant-ph",
    reportNumber = "IQuS@UW-21-001",
    doi = "10.1103/PhysRevD.103.094501",
    journal = "Phys. Rev. D",
    volume = "103",
    number = "9",
    pages = "094501",
    year = "2021"
}

@article{Atas:2021ext,
    author = "Atas, Yasar Y. and Zhang, Jinglei and Lewis, Randy and Jahanpour, Amin and Haase, Jan F. and Muschik, Christine A.",
    title = "{SU(2) hadrons on a quantum computer via a variational approach}",
    eprint = "2102.08920",
    archivePrefix = "arXiv",
    primaryClass = "quant-ph",
    doi = "10.1038/s41467-021-26825-4",
    journal = "Nature Commun.",
    volume = "12",
    number = "1",
    pages = "6499",
    year = "2021"
}

@article{Hayata:2024fnh,
    author = "Hayata, Tomoya and Hidaka, Yoshimasa",
    title = "{Floquet evolution of the q-deformed SU(3)1 Yang-Mills theory on a two-leg ladder}",
    eprint = "2409.20263",
    archivePrefix = "arXiv",
    primaryClass = "hep-lat",
    reportNumber = "RIKEN-iTHEMS-Report-24, YITP-24-116",
    doi = "10.1103/PhysRevD.111.034513",
    journal = "Phys. Rev. D",
    volume = "111",
    number = "3",
    pages = "034513",
    year = "2025"
}

@article{De:2024smi,
    author = "De, Arinjoy and others",
    title = "{Observation of string-breaking dynamics in a quantum simulator}",
    eprint = "2410.13815",
    archivePrefix = "arXiv",
    primaryClass = "quant-ph",
    month = "10",
    year = "2024"
}

@article{Crippa:2024hso,
    author = "Crippa, Arianna and Jansen, Karl and Rinaldi, Enrico",
    title = "{Analysis of the confinement string in (2+1)-dimensional Quantum Electrodynamics with a trapped-ion quantum computer}",
    eprint = "2411.05628",
    archivePrefix = "arXiv",
    primaryClass = "hep-lat",
    doi = "10.1038/s42005-025-02465-8",
    journal = "Commun. Phys.",
    volume = "9",
    number = "1",
    pages = "46",
    year = "2026"
}

@article{Ciavarella:2024lsp,
    author = "Ciavarella, Anthony N.",
    title = "{String breaking in the heavy quark limit with scalable circuits}",
    eprint = "2411.05915",
    archivePrefix = "arXiv",
    primaryClass = "quant-ph",
    doi = "10.1103/PhysRevD.111.054501",
    journal = "Phys. Rev. D",
    volume = "111",
    number = "5",
    pages = "054501",
    year = "2025"
}

@article{Than:2024zaj,
    author = "Than, Anton T. and others",
    title = "{The phase diagram of quantum chromodynamics in one dimension on a quantum computer}",
    eprint = "2501.00579",
    archivePrefix = "arXiv",
    primaryClass = "quant-ph",
    doi = "10.1038/s41467-025-65198-w",
    journal = "Nature Commun.",
    volume = "16",
    number = "1",
    pages = "10288",
    year = "2025"
}

@article{Alexandrou:2025vaj,
    author = {Alexandrou, Constantia and Athenodorou, Andreas and Blekos, Kostas and Polykratis, Georgios and K{\"u}hn, Stefan},
    title = "{Realizing string breaking dynamics in a Z2 lattice gauge theory on quantum hardware}",
    eprint = "2504.13760",
    archivePrefix = "arXiv",
    primaryClass = "hep-lat",
    doi = "10.1103/r6sr-dv13",
    journal = "Phys. Rev. D",
    volume = "112",
    number = "11",
    pages = "114506",
    year = "2025"
}

@article{DiMarcantonio:2025cmf,
    author = "Di Marcantonio, Francesco and Pradhan, Sunny and Vallecorsa, Sofia and Ba{\~n}uls, Mari Carmen and Ortega, Enrique Rico",
    title = "{Roughening and dynamics of an electric flux string in a (2+1)D lattice gauge theory}",
    eprint = "2505.23853",
    archivePrefix = "arXiv",
    primaryClass = "hep-lat",
    reportNumber = "CERN-TH-2025-105",
    doi = "10.1038/s42005-026-02659-8",
    journal = "Commun. Phys.",
    volume = "9",
    number = "1",
    pages = "171",
    year = "2026"
}

@article{Cobos:2025krn,
    author = {Cobos, Jes{\'u}s and Fraxanet, Joana and Benito, C{\'e}sar and di Marcantonio, Francesco and Rivero, Pedro and Kap{\'a}s, Korn{\'e}l and Werner, Mikl{\'o}s Antal and Legeza, {\"O}rs and Bermudez, Alejandro and Rico, Enrique},
    title = "{Real-Time Dynamics in a (2+1)-D Gauge Theory: The Stringy Nature on a Superconducting Quantum Simulator}",
    eprint = "2507.08088",
    archivePrefix = "arXiv",
    primaryClass = "quant-ph",
    reportNumber = "CERN-TH-2025-111",
    month = "7",
    year = "2025"
}

@article{Rosanowski:2025nck,
    author = "Rosanowski, Emil Otis and Crippa, Arianna and Funcke, Lena and Itaborai, Paulo Vitor and Jansen, Karl and Singh, Simran",
    title = "{(2+1)D quantum electrodynamics at finite density on a quantum computer}",
    eprint = "2509.20558",
    archivePrefix = "arXiv",
    primaryClass = "hep-lat",
    doi = "10.1103/3ntp-l3s7",
    journal = "Phys. Rev. D",
    volume = "114",
    number = "1",
    pages = "014501",
    year = "2026"
}

@article{Halimeh:2025vvp,
    author = "Halimeh, Jad C. and Mueller, Niklas and Knolle, Johannes and Papi{\'c}, Zlatko and Davoudi, Zohreh",
    title = "{Quantum simulation of out-of-equilibrium dynamics in gauge theories}",
    eprint = "2509.03586",
    archivePrefix = "arXiv",
    primaryClass = "quant-ph",
    month = "9",
    year = "2025"
}

@article{Cao:2026qky,
    author = "Cao, Jiahao and Joshi, Rohan and Tian, Yizhuo and Srivatsa, N. S. and Halimeh, Jad C.",
    title = "{String Breaking and Glueball Dynamics in $2+1$D Quantum Link Electrodynamics}",
    eprint = "2601.16166",
    archivePrefix = "arXiv",
    primaryClass = "hep-lat",
    month = "1",
    year = "2026"
}

@article{Majcen:2026sfm,
    author = "Majcen, Peter and Osborne, Jesse J. and Hauke, Philipp and Yang, Bing and Montangero, Simone and Halimeh, Jad C.",
    title = "{Towards $2+1$D quantum electrodynamics on a cold-atom quantum simulator}",
    eprint = "2602.04948",
    archivePrefix = "arXiv",
    primaryClass = "cond-mat.quant-gas",
    month = "2",
    year = "2026"
}

@article{Chen:2026tvd,
    author = {Chen, Jiunn-Wei and Chen, Yu-Ting and Meher, Ghanashyam and M{\"u}ller, Berndt and Sch{\"a}fer, Andreas and Yao, Xiaojun},
    title = "{Local thermalization of SU(2) lattice gauge fields on quantum computers}",
    eprint = "2603.23948",
    archivePrefix = "arXiv",
    primaryClass = "hep-lat",
    reportNumber = "IQuS@UW-21-122, IQuS@UW-21-122",
    doi = "10.1007/JHEP10(2026)137",
    journal = "JHEP",
    volume = "10",
    pages = "137",
    year = "2026"
}

@article{Gupta:2026tcg,
    author = "Gupta, Navya and Mathew, Emil and Kadam, Saurabh V. and Stryker, Jesse R. and Bapat, Aniruddha and Mueller, Niklas and Davoudi, Zohreh and Raychowdhury, Indrakshi",
    title = "{String-breaking statics and dynamics in a (1+1)D SU(2) lattice gauge theory}",
    eprint = "2603.24698",
    archivePrefix = "arXiv",
    primaryClass = "hep-lat",
    reportNumber = "UMD-PP-026-02; IQuS@UW-21-122",
    month = "3",
    year = "2026"
}

@article{Joshi:2026hfe,
    author = "Joshi, Rohan and Tian, Yizhuo and Hemery, Kevin and Srivatsa, N. S. and Osborne, Jesse J. and Dreyer, Henrik and Rinaldi, Enrico and Halimeh, Jad C.",
    title = "{Observation of genuine $2+1$D string dynamics in a U$(1)$ lattice gauge theory with a tunable plaquette term on a trapped-ion quantum computer}",
    eprint = "2604.07436",
    archivePrefix = "arXiv",
    primaryClass = "quant-ph",
    month = "4",
    year = "2026"
}

@article{Chandrasekharan:1996ih,
    author = "Chandrasekharan, S. and Wiese, U. J.",
    title = "{Quantum link models: A Discrete approach to gauge theories}",
    eprint = "hep-lat/9609042",
    archivePrefix = "arXiv",
    reportNumber = "MIT-CTP-2573, CTP-2573",
    doi = "10.1016/S0550-3213(97)00006-0",
    journal = "Nucl. Phys. B",
    volume = "492",
    pages = "455--474",
    year = "1997"
}

@article{Gandon:2026das,
    author = "Gandon, Anthony and Mariani, Alessandro and Banerjee, Debasish and Huffman, Emilie and Kanwar, Gurtej and Tacchino, Francesco and Wiese, Uwe-Jens and Tavernelli, Ivano",
    title = "{String dynamics of a (2+1)D U(1) quantum link model on a digital quantum computer}",
    eprint = "2606.19601",
    archivePrefix = "arXiv",
    primaryClass = "quant-ph",
    month = "6",
    year = "2026"
}

@article{Bacciconi:2026qrs,
    author = "Bacciconi, Zeno and Frau, Martina and Tagliacozzo, Luca and Caselle, Michele and Dalmonte, Marcello",
    title = "{Pulling strings in real time: flux tube dynamics in (2+1)-d $\mathbb{Z}_2$-Higgs Gauge Theories}",
    eprint = "2608.27561",
    archivePrefix = "arXiv",
    primaryClass = "quant-ph",
    month = "8",
    year = "2026"
}

@article{Xu:2025abo,
    author = "Xu, Kaidi and Borla, Umberto and Moroz, Sergej and Halimeh, Jad C.",
    title = "{String Breaking Dynamics and Glueball Formation in a $2+1$D Lattice Gauge Theory}",
    eprint = "2507.01950",
    archivePrefix = "arXiv",
    primaryClass = "hep-lat",
    month = "7",
    year = "2025"
}

@article{Liu:2024lut,
    author = "Liu, Ying and Zhang, Wei-Yong and Zhu, Zi-Hang and He, Ming-Gen and Yuan, Zhen-Sheng and Pan, Jian-Wei",
    title = "{String-Breaking Mechanism in a Lattice Schwinger Model Simulator}",
    eprint = "2411.15443",
    archivePrefix = "arXiv",
    primaryClass = "cond-mat.quant-gas",
    doi = "10.1103/mwy1-v9hk",
    journal = "Phys. Rev. Lett.",
    volume = "135",
    number = "10",
    pages = "101902",
    year = "2025"
}

@article{Ciavarella:2026tau,
    author = "Ciavarella, Anthony N. and de Putter, Roland and Younis and Rrapaj, Ermal",
    title = "{Quantum Simulations of Two-Dimensional Non-Abelian Adjoint String Breaking}",
    eprint = "2608.28752",
    archivePrefix = "arXiv",
    primaryClass = "hep-lat",
    month = "8",
    year = "2026"
}

@article{Atas:2022dqm,
    author = "Atas, Yasar Y. and Haase, Jan F. and Zhang, Jinglei and Wei, Victor and Pfaendler, Sieglinde M. -L. and Lewis, Randy and Muschik, Christine A.",
    title = "{Simulating one-dimensional quantum chromodynamics on a quantum computer: Real-time evolutions of tetra- and pentaquarks}",
    eprint = "2207.03473",
    archivePrefix = "arXiv",
    primaryClass = "quant-ph",
    doi = "10.1103/PhysRevResearch.5.033184",
    journal = "Phys. Rev. Res.",
    volume = "5",
    number = "3",
    pages = "033184",
    year = "2023"
}

@article{Cochran:2024rwe,
    author = "Cochran, Tyler A. and others",
    title = "{Visualizing dynamics of charges and strings in (2 + 1)D lattice gauge theories}",
    eprint = "2409.17142",
    archivePrefix = "arXiv",
    primaryClass = "quant-ph",
    doi = "10.1038/s41586-025-08999-9",
    journal = "Nature",
    volume = "642",
    number = "8067",
    pages = "315--320",
    year = "2025"
}

@article{Gonzalez-Cuadra:2024xul,
    author = "Gonzalez-Cuadra, Daniel and others",
    title = "{Observation of string breaking on a (2 + 1)D Rydberg quantum simulator}",
    eprint = "2410.16558",
    archivePrefix = "arXiv",
    primaryClass = "quant-ph",
    doi = "10.1038/s41586-025-09051-6",
    journal = "Nature",
    volume = "642",
    number = "8067",
    pages = "321--326",
    year = "2025"
}

@article{Mathis:2020fuo,
    author = "Mathis, Simon V. and Mazzola, Guglielmo and Tavernelli, Ivano",
    title = "{Toward scalable simulations of Lattice Gauge Theories on quantum computers}",
    eprint = "2005.10271",
    archivePrefix = "arXiv",
    primaryClass = "quant-ph",
    doi = "10.1103/PhysRevD.102.094501",
    journal = "Phys. Rev. D",
    volume = "102",
    number = "9",
    pages = "094501",
    year = "2020"
}

@article{Murairi:2022zdg,
    author = "Murairi, Edison M. and Cervia, Michael J. and Kumar, Hersh and Bedaque, Paulo F. and Alexandru, Andrei",
    title = "{How many quantum gates do gauge theories require?}",
    eprint = "2208.11789",
    archivePrefix = "arXiv",
    primaryClass = "hep-lat",
    doi = "10.1103/PhysRevD.106.094504",
    journal = "Phys. Rev. D",
    volume = "106",
    number = "9",
    pages = "094504",
    year = "2022"
}

@article{Balaji:2025afl,
    author = "Balaji, Praveen and Conefrey-Shinozaki, Cian{\'a}n and Draper, Patrick and Elhaderi, Jason K. and Gupta, Drishti and Hidalgo, Luis and Lytle, Andrew and Rinaldi, Enrico",
    title = "{Quantum circuits for SU(3) lattice gauge theory}",
    eprint = "2503.08866",
    archivePrefix = "arXiv",
    primaryClass = "hep-lat",
    doi = "10.1103/k8f6-yft8",
    journal = "Phys. Rev. D",
    volume = "112",
    number = "5",
    pages = "054511",
    year = "2025"
}

@article{Rhodes:2024zbr,
    author = "Rhodes, Mason L. and Kreshchuk, Michael and Pathak, Shivesh",
    title = "{Exponential Improvements in the Simulation of Lattice Gauge Theories Using Near-Optimal Techniques}",
    eprint = "2405.10416",
    archivePrefix = "arXiv",
    primaryClass = "quant-ph",
    doi = "10.1103/PRXQuantum.5.040347",
    journal = "PRX Quantum",
    volume = "5",
    number = "4",
    pages = "040347",
    year = "2024"
}

@article{DiMeglio:2023nsa,
    author = "Di Meglio, Alberto and others",
    title = "{Quantum Computing for High-Energy Physics: State of the Art and Challenges}",
    eprint = "2307.03236",
    archivePrefix = "arXiv",
    primaryClass = "quant-ph",
    reportNumber = "FERMILAB-PUB-23-468-ETD",
    doi = "10.1103/PRXQuantum.5.037001",
    journal = "PRX Quantum",
    volume = "5",
    number = "3",
    pages = "037001",
    year = "2024"
}

@article{Shaw:2020udc,
    author = "Shaw, Alexander F. and Lougovski, Pavel and Stryker, Jesse R. and Wiebe, Nathan",
    title = "{Quantum Algorithms for Simulating the Lattice Schwinger Model}",
    eprint = "2002.11146",
    archivePrefix = "arXiv",
    primaryClass = "quant-ph",
    reportNumber = "INT-PUB-20-008",
    doi = "10.22331/q-2020-08-10-306",
    journal = "Quantum",
    volume = "4",
    pages = "306",
    year = "2020"
}

@article{Cataldi:2025cyo,
    author = "Cataldi, Giovanni and Orlando, Simone and Halimeh, Jad C.",
    title = "{Real-Time String Dynamics in a 2+1D Non-Abelian Lattice Gauge Theory: String Breaking, Glueball Formation, Baryon Blockade, and Tension Reduction}",
    eprint = "2509.08868",
    archivePrefix = "arXiv",
    primaryClass = "hep-lat",
    doi = "10.1103/52gk-hh7y",
    journal = "Phys. Rev. Lett.",
    volume = "137",
    number = "16",
    pages = "161902",
    year = "2026"
}

@article{John:2026gut,
    author = "John, Manuel and Pareek, Keshav and Tirler, Peter and Gollerthan, Tim and Meth, Michael and Gerster, Lukas and Zoller, Peter and Gonz{\'a}lez-Cuadra, Daniel and Zache, Torsten V. and Ringbauer, Martin",
    title = "{Non-Abelian String-Breaking Dynamics on a Qudit Quantum Computer}",
    eprint = "2605.05841",
    archivePrefix = "arXiv",
    primaryClass = "quant-ph",
    month = "5",
    year = "2026"
}

@article{Bauer:2026rvd,
    author = "Bauer, Christian W. and others",
    title = "{Quantum Simulation of Hadronization: From String Breaking to Event Generation}",
    eprint = "2611.00214",
    archivePrefix = "arXiv",
    primaryClass = "hep-ph",
    month = "10",
    year = "2026"
}

@article{Bauer:2025nzf,
    author = "Bauer, Christian W.",
    title = "{Efficient use of quantum computers for collider physics}",
    eprint = "2503.16602",
    archivePrefix = "arXiv",
    primaryClass = "hep-ph",
    doi = "10.1007/JHEP11(2025)108",
    journal = "JHEP",
    volume = "11",
    pages = "108",
    year = "2025"
}

@article{Nagata:2021ugx,
    author = "Nagata, Keitaro",
    title = "{Finite-density lattice QCD and sign problem: Current status and open problems}",
    eprint = "2108.12423",
    archivePrefix = "arXiv",
    primaryClass = "hep-lat",
    doi = "10.1016/j.ppnp.2022.103991",
    journal = "Prog. Part. Nucl. Phys.",
    volume = "127",
    pages = "103991",
    year = "2022"
}

@article{Alexandru:2016gsd,
    author = "Alexandru, Andrei and Basar, Gokce and Bedaque, Paulo F. and Vartak, Sohan and Warrington, Neill C.",
    title = "{Monte Carlo Study of Real Time Dynamics on the Lattice}",
    eprint = "1605.08040",
    archivePrefix = "arXiv",
    primaryClass = "hep-lat",
    doi = "10.1103/PhysRevLett.117.081602",
    journal = "Phys. Rev. Lett.",
    volume = "117",
    number = "8",
    pages = "081602",
    year = "2016"
}

@article{Feynman:1981tf,
    author = "Feynman, Richard P.",
    editor = "Brown, L. M.",
    title = "{Simulating physics with computers}",
    doi = "10.1007/BF02650179",
    journal = "Int. J. Theor. Phys.",
    volume = "21",
    pages = "467--488",
    year = "1982"
}

@article{Feynman:1981ss,
    author = "Feynman, Richard P.",
    title = "{The Qualitative Behavior of Yang-Mills Theory in (2+1)-Dimensions}",
    reportNumber = "Print-81-0190 (CAL TECH)",
    doi = "10.1016/0550-3213(81)90005-5",
    journal = "Nucl. Phys. B",
    volume = "188",
    pages = "479--512",
    year = "1981"
}

@article{kivlichan2020improved,
       author = {{Kivlichan}, Ian D. and {Gidney}, Craig and {Berry}, Dominic W. and {Wiebe}, Nathan and {McClean}, Jarrod and {Sun}, Wei and {Jiang}, Zhang and {Rubin}, Nicholas and {Fowler}, Austin and {Aspuru-Guzik}, Al{\'a}n and {Neven}, Hartmut and {Babbush}, Ryan},
        title = "{Improved Fault-Tolerant Quantum Simulation of Condensed-Phase Correlated Electrons via Trotterization}",
      journal = {Quantum},
         year = 2020,
        month = jul,
       volume = {4},
        pages = {296},
          doi = {10.22331/q-2020-07-16-296},
archivePrefix = {arXiv},
       eprint = {1902.10673},
 primaryClass = {quant-ph},
       adsurl = {https://ui.adsabs.harvard.edu/abs/2020Quant...4..296K}
}

@article{lee2021even,
       author = {{Lee}, Joonho and {Berry}, Dominic W. and {Gidney}, Craig and {Huggins}, William J. and {McClean}, Jarrod R. and {Wiebe}, Nathan and {Babbush}, Ryan},
        title = "{Even More Efficient Quantum Computations of Chemistry Through Tensor Hypercontraction}",
      journal = {PRX Quantum},
         year = 2021,
        month = jul,
       volume = {2},
       number = {3},
          eid = {030305},
        pages = {030305},
          doi = {10.1103/PRXQuantum.2.030305},
archivePrefix = {arXiv},
       eprint = {2011.03494},
 primaryClass = {quant-ph},
       adsurl = {https://ui.adsabs.harvard.edu/abs/2021PRXQ....2c0305L}
}

@misc{charles2305simulating,
       author = {{Charles}, Clement and {Gustafson}, Erik J. and {Hardt}, Elizabeth and {Herren}, Florian and {Hogan}, Norman and {Lamm}, Henry and {Starecheski}, Sara and {Van de Water}, Ruth S. and {Wagman}, Michael L.},
        title = "{Simulating $\mathbb{Z}_2$ lattice gauge theory on a quantum computer}",
archivePrefix = {arXiv},
       eprint = {2305.02361},
 primaryClass = {hep-lat},
       adsurl = {https://ui.adsabs.harvard.edu/abs/2023arXiv230502361C}
}

@article{ezzell2022dynamical,
    author = "Ezzell, Nic and Pokharel, Bibek and Tewala, Lina and Quiroz, Gregory and Lidar, Daniel A.",
    title = "{Dynamical decoupling for superconducting qubits: A performance survey}",
    eprint = "2207.03670",
    archivePrefix = "arXiv",
    primaryClass = "quant-ph",
    doi = "10.1103/PhysRevApplied.20.064027",
    journal = "Phys. Rev. Applied",
    volume = "20",
    number = "6",
    pages = "064027",
    year = "2023"
}

@article{niu2022effects,
    author = "Niu, Siyuan and Todri-Sanial, Aida",
    title = "{Effects of Dynamical Decoupling and Pulse-Level Optimizations on IBM Quantum Computers}",
    eprint = "2204.01471",
    archivePrefix = "arXiv",
    primaryClass = "quant-ph",
    doi = "10.1109/TQE.2022.3203153",
    journal = "IEEE Trans. Quantum Eng.",
    volume = "3",
    pages = "1--10",
    year = "2022"
}

@article{viola1999dynamical,
    author = "Viola, Lorenza and Knill, Emanuel and Lloyd, Seth",
    title = "{Dynamical decoupling of open quantum systems}",
    eprint = "quant-ph/9809071",
    archivePrefix = "arXiv",
    doi = "10.1103/PhysRevLett.82.2417",
    journal = "Phys. Rev. Lett.",
    volume = "82",
    pages = "2417--2421",
    year = "1999"
}

@article{bennett1996purification,
       author = {{Bennett}, Charles H. and {Brassard}, Gilles and {Popescu}, Sandu and {Schumacher}, Benjamin and {Smolin}, John A. and {Wootters}, William K.},
        title = "{Purification of Noisy Entanglement and Faithful Teleportation via Noisy Channels}",
      journal = {\prl},
         year = 1996,
        month = jan,
       volume = {76},
       number = {5},
        pages = {722-725},
          doi = {10.1103/PhysRevLett.76.722},
archivePrefix = {arXiv},
       eprint = {quant-ph/9511027},
 primaryClass = {quant-ph},
       adsurl = {https://ui.adsabs.harvard.edu/abs/1996PhRvL..76..722B}
}

@article{wallman2016noise,
       author = {{Wallman}, Joel J. and {Emerson}, Joseph},
        title = "{Noise tailoring for scalable quantum computation via randomized compiling}",
      journal = {\pra},
         year = 2016,
        month = nov,
       volume = {94},
       number = {5},
          eid = {052325},
        pages = {052325},
          doi = {10.1103/PhysRevA.94.052325},
archivePrefix = {arXiv},
       eprint = {1512.01098},
 primaryClass = {quant-ph},
       adsurl = {https://ui.adsabs.harvard.edu/abs/2016PhRvA..94e2325W}
}

@article{cai2019constructing,
   title={Constructing Smaller Pauli Twirling Sets for Arbitrary Error Channels},
   volume={9},
   ISSN={2045-2322},
   url={http://dx.doi.org/10.1038/s41598-019-46722-7},
   DOI={10.1038/s41598-019-46722-7},
   number={1},
   journal={Scientific Reports},
   publisher={Springer Science and Business Media LLC},
   author={Cai, Zhenyu and Benjamin, Simon C.},
   year={2019},
   archivePrefix = {arXiv},
   eprint = {1807.04973},
   primaryClass = {quant-ph},
   month=aug }

@ARTICLE{kim2023evidence,
       author = {{Kim}, Youngseok and {Eddins}, Andrew and {Anand}, Sajant and {Wei}, Ken Xuan and {van den Berg}, Ewout and {Rosenblatt}, Sami and {Nayfeh}, Hasan and {Wu}, Yantao and {Zaletel}, Michael and {Temme}, Kristan and {Kandala}, Abhinav},
        title = "{Evidence for the utility of quantum computing before fault tolerance}",
      journal = {Nature},
         year = 2023,
        month = jun,
       volume = {618},
       number = {7965},
        pages = {500-505},
          doi = {10.1038/s41586-023-06096-3},
       adsurl = {https://ui.adsabs.harvard.edu/abs/2023Natur.618..500K}
}

@article{Kim-error-mitigation,
    author = "Kim, Youngseok and Wood, Christopher J. and Yoder, Theodore J. and Merkel, Seth T. and Gambetta, Jay M. and Temme, Kristan and Kandala, Abhinav",
    title = "{Scalable error mitigation for noisy quantum circuits produces competitive expectation values}",
    eprint = "2108.09197",
    archivePrefix = "arXiv",
    primaryClass = "quant-ph",
    doi = "10.1038/s41567-022-01914-3",
    journal = "Nature Phys.",
    volume = "19",
    number = "5",
    pages = "752--759",
    year = "2023"
}

@ARTICLE{Li-error-mitigation,
       author = {{Li}, Ying and {Benjamin}, Simon C.},
        title = "{Efficient variational quantum simulator incorporating active error minimisation}",
      journal = {arXiv e-prints},
         year = 2016,
        month = nov,
          eid = {arXiv:1611.09301},
        pages = {arXiv:1611.09301},
          doi = {10.48550/arXiv.1611.09301},
archivePrefix = {arXiv},
       eprint = {1611.09301},
 primaryClass = {quant-ph},
       adsurl = {https://ui.adsabs.harvard.edu/abs/2016arXiv161109301L}
}

@ARTICLE{Temme-error-mitigation,
       author = {{Temme}, Kristan and {Bravyi}, Sergey and {Gambetta}, Jay M.},
        title = "{Error Mitigation for Short-Depth Quantum Circuits}",
      journal = {\prl},
         year = 2017,
        month = nov,
       volume = {119},
       number = {18},
          eid = {180509},
        pages = {180509},
          doi = {10.1103/PhysRevLett.119.180509},
archivePrefix = {arXiv},
       eprint = {1612.02058},
 primaryClass = {quant-ph},
       adsurl = {https://ui.adsabs.harvard.edu/abs/2017PhRvL.119r0509T}
}

@article{choi2026quantum,
 author = {{Choi}, Seokwon and {Chowdhury}, Talal Ahmed and {Yu}, Kwangmin},
        title = "{Quantum utility-scale error mitigation for quantum quench dynamics in Heisenberg spin chains}",
      journal = {Physica Scripta},
         year = 2026,
        month = jan,
       volume = {101},
       number = {3},
          eid = {035103},
        pages = {035103},
          doi = {10.1088/1402-4896/ae37a8},
archivePrefix = {arXiv},
       eprint = {2506.20125},
 primaryClass = {quant-ph},
       adsurl = {https://ui.adsabs.harvard.edu/abs/2026PhyS..101c5103C}
}

@ARTICLE{chowdhury2026quantum,
       author = {{Chowdhury}, Talal Ahmed and {Korepin}, Vladimir and {Pascuzzi}, Vincent R. and {Yu}, Kwangmin},
        title = "{Quantum utility in simulating the real-time dynamics of the Fermi-Hubbard model using superconducting quantum computers}",
      journal = {Applied Physics Reviews},
         year = 2026,
        month = mar,
       volume = {13},
       number = {1},
          eid = {011434},
        pages = {011434},
          doi = {10.1063/5.0306069},
archivePrefix = {arXiv},
       eprint = {2509.14196},
 primaryClass = {quant-ph},
       adsurl = {https://doi.org/10.1063/5.0306069},
    publisher = {AIP Publishing}
}

@article{giurgica2020digital,
  title={Digital zero noise extrapolation for quantum error mitigation},
  author={Tudor Giurgica-Tiron and Yousef Hindy and Ryan LaRose and Andrea Mari and William J. Zeng},
  journal={2020 IEEE International Conference on Quantum Computing and Engineering (QCE)},
  year={2020},
  pages={306-316},
  archivePrefix = {arXiv},
  eprint = {2005.10921},
  primaryClass = {quant-ph}
}

@article{chowdhury2026quantum-GN,
      title={Quantum Simulation of the Real-time Dynamics in the multi-flavor Gross-Neveu Model at the utility scale using Superconducting Quantum Computers}, 
      author={Talal Ahmed Chowdhury and Seokwon Choi and Kyoungchul Kong and Kwangmin Yu},
      year={2026},
      eprint={2605.05479},
      archivePrefix={arXiv},
      primaryClass={quant-ph},
      url={https://arxiv.org/abs/2605.05479}, 
      journal={arXiv preprint arXiv:2605.05479},
}


\clearpage
\section*{Appendix}
\appendix

\section{One-plaquette electric-flux cutoff dependence}
\label{app:one-plaquette-flux-cutoff}

We consider the case where the cutoff $j_{\max}$ specifies the largest electric flux a link is
\emph{allowed} to carry, not the flux with which it is prepared. For
$j_{\max}=\tfrac32$, each link can carry $j=0,\tfrac12,1,$ or
$\tfrac32$. We nevertheless prepare the same string at every cutoff:
two links carry $j=\tfrac12$ and two carry $j=0$. The two static
fundamental charges and the Hamiltonian coefficients
($g_E=50$, $g_B=w=1$, and $m=18.75$) are also unchanged.

The mass is set by the transition on the \emph{initial string}. A
fermion hop that lowers one string link from $j=\tfrac12$ to $j=0$
releases $3g_E/4$ in electric energy. Matching this to the mass cost
$2m$ gives the leading strong-coupling resonance $m=3g_E/8=18.75$.
Raising $j_{\max}$ allows the evolution to populate higher-flux
states; it does not require retuning the mass to a different transition.
For $j_{\max}=\tfrac32$, the probability of finding at least one link
at $j=\tfrac32$ is zero initially and reaches a maximum of
$1.48\times10^{-7}$ over the 681 sampled times through $t=0.85$.

 \paragraph{Site ordering and initial state.--}
We label the sites consecutively around the square, starting at the
lower-left corner and proceeding counterclockwise along the bottom edge:
\[
v_0=(0,0),\quad v_1=(1,0),\quad
v_2=(1,1),\quad v_3=(0,1).
\]
The static charges sit at $v_0$ and $v_2$. The initial dynamical
matter occupies the other diagonal: the odd sites $(1,0)$ and $(0,1)$
each contain two fermions, while the even sites $(0,0)$ and $(1,1)$
are empty. The static charges do not count toward these occupations.
Thus, in our cyclic site order,
\[
(n_{v_0},n_{v_1},n_{v_2},n_{v_3})=(0,2,0,2),
\qquad N_{\rm matter}=4.
\]
If instead the sites are numbered by $2n_x+n_y$, their order is
$(0,0),(0,1),(1,0),(1,1)$, and the same occupations read
$(0,2,2,0)$. All occupation tuples below use the cyclic order.

The initial string follows the bottom and right edges,
$v_0\to v_1\to v_2$. Each of these two links carries $j=\tfrac12$
and contributes $j(j+1)=3/4$ to the electric Casimir; the other two
links carry $j=0$. The initial Casimir per link is therefore identical at all three cutoffs:
$C(0)=0.375$.
Increasing the cutoff does not change this initial state. It changes
which configurations the Hamiltonian can reach during evolution.
In particular, amplitude can enter a higher-flux configuration and
later return to the zero-flux sector. An observable that selects
zero flux at the measurement time can therefore still depend on
$j_{\max}$.

\paragraph{Cutoff comparison.--}
We retain all link representations up to and including $j_{\max}$.
At fixed $N_{\rm matter}=4$, the complete gauge-invariant sector has
54 states for $j_{\max}=\tfrac12$, 154 for $j_{\max}=1$, and 258 for
$j_{\max}=\tfrac32$. We diagonalized the Hamiltonian in each complete
sector and evaluated the observables at 681 equally spaced times from
$t=0$ to $0.85$, with spacing $0.00125$ in hopping units ($w=1$).
These are exact-diagonalization results for each finite cutoff:
no Krylov reduction, circuit synthesis, or hardware measurement
enters the comparison.

Table~\ref{tab:one-plaquette-flux-cutoff} distinguishes the value
at the final time from the largest change anywhere on the sampled
time grid. For the probability of screening both charges with no
residual flux, the largest change was $5.59\times10^{-5}$ on adding
$j=1$ and $2.57\times10^{-8}$ on further adding $j=\tfrac32$.
The sensitivity depends on the observable: the shortest-string
probability changed by as much as $1.19\times10^{-3}$ on adding $j=1$.
Thus the small change in the screened, zero-flux probability is a
result of the evolution, not a consequence of how that observable
is defined.

\begin{table*}[t]
\centering
\caption{Dependence of the one-plaquette observables on the
electric-flux cutoff. The first three numerical columns give absolute
expectation values at $t=0.85$. The last two give
$D_{a,b}=\max_{t\ {\rm sampled}}
|\langle O\rangle_{j_{\max}=b}(t)-\langle O\rangle_{j_{\max}=a}(t)|$,
the largest absolute difference between successive cutoffs on the
681-point grid. These differences are not statistical uncertainties.} \vspace{0.5cm}
\label{tab:one-plaquette-flux-cutoff}
\begin{tabular}{lrrrrr}
\hline
Observable & $j_{\max}=1/2$ & $j_{\max}=1$ & $j_{\max}=3/2$
           & $D_{1/2,1}$ & $D_{1,3/2}$ \\
\hline
Initial-string survival
 & 0.17409545 & 0.17352224 & 0.17352188
 & $1.19\times10^{-3}$ & $4.01\times10^{-6}$ \\
Shortest-string probability
 & 0.51348699 & 0.51294193 & 0.51294208
 & $1.19\times10^{-3}$ & $4.28\times10^{-6}$ \\
Electric Casimir per link
 & 0.25163886 & 0.25197296 & 0.25197254
 & $5.16\times10^{-4}$ & $2.73\times10^{-6}$ \\
Single-occupancy density
 & 0.24310295 & 0.24336532 & 0.24336568
 & $5.97\times10^{-4}$ & $1.51\times10^{-6}$ \\
Staggered-occupation proxy
 & 0.16514077 & 0.16526494 & 0.16526508
 & $2.99\times10^{-4}$ & $7.67\times10^{-7}$ \\
Mean endpoint screening
 & 0.32946907 & 0.32934050 & 0.32934049
 & $1.29\times10^{-4}$ & $8.08\times10^{-8}$ \\
Both endpoints screened
 & 0.17309738 & 0.17304187 & 0.17304184
 & $5.55\times10^{-5}$ & $2.33\times10^{-8}$ \\
Both screened and all links at zero flux
 & 0.17304818 & 0.17299230 & 0.17299227
 & $5.59\times10^{-5}$ & $2.57\times10^{-8}$ \\
\hline
\end{tabular}
\end{table*}

\paragraph{Independent check of the zero-flux probability.--}
The last row can also be obtained without applying the screening
projector. If every link has $j=0$, no link can supply color at
either endpoint. Gauss's law then requires one dynamical fermion at
each static charge, coupled to that charge as a local singlet.
This fixes the dynamical fermion occupations at the
two charged sites to $n_{v_0}=n_{v_2}=1$. The two sites without static charges
must also be color singlets. With no incident flux, either site may
be empty or doubly occupied, but it cannot be singly occupied.
Since two of the four dynamical fermions remain to be placed, they
must occupy $v_1$ together or $v_3$ together. The only possibilities,
in cyclic order, are therefore
\[
(1,2,1,0)\qquad\text{and}\qquad(1,0,1,2).
\]
With all links at $j=0$, each tuple specifies a single physical state.
At $j_{\max}=\tfrac32$ and $t=0.85$, their probabilities sum to
$\sim 0.173$, reproducing the last row in Table~\ref{tab:one-plaquette-flux-cutoff}. The converse does not
hold: both endpoints can be screened while a closed flux loop remains.
Such configurations contribute to the second-to-last row but not to the
last.

\paragraph{Numerical cross-checks and scope.--}
We first counted the allowed states a second way. At each site, the
matter, the ends of the attached links, and any static charge must
combine to give zero total color. Counting the states that satisfy
this rule again gave 54, 154, and 258 states for the three cutoffs.

We next checked the Hamiltonian matrix, which gives the energy of each
state and tells us which states the Hamiltonian connects. For the
258-state case, we built this matrix a second way, directly from the
link and fermion operators. We compared the two matrices one number
at a time; the largest difference was $1.90\times10^{-13}$. For the
two smaller cutoffs, we compared with our previously saved matrices
and found no difference larger than $4\times10^{-12}$.

Then we checked the time evolution. Starting from the same string,
we computed the state at $t=0.85$ in two ways: by diagonalizing the
Hamiltonian and by applying the time-evolution operator directly.
For each of the 258 basis states, we compared the two predicted
amplitudes. None differed by more than $4\times10^{-13}$.

Finally, we checked whether the original 681 sampled times missed a
larger cutoff effect between samples. The evolution operator
$e^{-iHt}$ used above solves the Schr\"odinger equation,
$i\,d\ket{\psi(t)}/dt=H\ket{\psi(t)}$. As an independent check, we
solved this same equation numerically without diagonalizing $H$,
starting from the same initial string. We evaluated the observables
at 10,881 times over the same interval, $0\leq t\leq0.85$.

When we raised $j_{\max}$ from $1$ to $\tfrac32$, the largest
difference in the shortest-string probability was $4.29\times10^{-6}$
on the finer grid, compared with $4.28\times10^{-6}$ on the original
grid. For the probability that both endpoints were screened and all
links carried zero flux, both grids gave the same maximum difference,
$2.57\times10^{-8}$, to the precision shown. Sampling more times
therefore did not change our conclusion for this plaquette.
These results apply at the couplings and times tested; they do not
give a bound for longer times, different couplings, or two plaquettes.

\section{Single occupation and screening at the string endpoints}
\label{app:local-screening}

Let \(A\) and \(B\) denote the two sites carrying static fundamental
SU(2) charges. At either endpoint \(v\in\{A,B\}\), we distinguish two
questions: is there exactly one dynamical fermion at \(v\), and does
that fermion form a color singlet with the static source? The first is
a question about occupation; the second is a question about how the
two colors combine.

\paragraph{Single occupation.--}
Writing \(r\) and \(g\) for the two fundamental colors, the dynamical
fermion-number operator at site \(v\) is
\begin{equation}
\hat n_v =
\hat\psi^\dagger_{v,r}\hat\psi_{v,r}
+\hat\psi^\dagger_{v,g}\hat\psi_{v,g}.
\end{equation}
Each term counts the occupation of one color mode. The four local
matter states are \(\ket{0}_v\) (empty), \(\ket{r}_v\) and \(\ket{g}_v\)
(singly occupied), and \(\ket{rg}_v\) (doubly occupied).
The static source is a separate degree of freedom and does not
contribute to \(\hat n_v\). The projector onto single occupation is
therefore
\begin{equation}
\Pi_v^{(1)}
= \ket{r}_v\!\bra{r}_v+\ket{g}_v\!\bra{g}_v
= \hat n_v(2-\hat n_v).
\label{eq:app-single-occupation}
\end{equation}
The last equality follows by acting on a state of definite occupation:
the resultant polynomial \(n_v(2-n_v)\) gives \(0\), \(1\), and \(0\) for
\(n_v=0\), \(1\), and \(2\), respectively. Thus \(\Pi_v^{(1)}\)
retains either one-fermion color state, or any superposition of the
two, and annihilates the empty and doubly occupied states. The
superscript \((1)\) denotes \emph{one fermion}, not color \(j=1\).
For example, a hop that changes the one-plaquette matter configuration
from \((0,2,0,2)\) to \((1,1,0,2)\) changes the outcome of this test
at site \(0\) from zero to one without changing the static source.

\paragraph{Local color screening.--}
Single occupation is necessary but not sufficient for screening.
A single dynamical fermion and a static fundamental source each carry
SU(2) color \(j=\tfrac12\). Their combined color can be either a
singlet or a triplet,
\(\tfrac12\otimes\tfrac12=0\oplus1\); only the singlet neutralizes
the source locally. Let \(\mathbf Q_v\) denote the dynamical-matter
color generator and \(\mathbf B_v\) the static-source color generator.
Their scalar product is
\(\mathbf Q_v\!\cdot\!\mathbf B_v=\sum_{a=1}^{3}Q_v^a B_v^a\),
where \(a\) labels the three internal SU(2) generators, not spatial
directions. In the singly occupied sector,
\(\mathbf Q_v^2=\mathbf B_v^2=3/4\), so
\begin{equation}
\mathbf Q_v\!\cdot\!\mathbf B_v
=\tfrac12\bigl[(\mathbf Q_v+\mathbf B_v)^2
               -\mathbf Q_v^2-\mathbf B_v^2\bigr]
=
\begin{cases}
-3/4, & \text{singlet},\\
+1/4, & \text{triplet}.
\end{cases}
\end{equation}
The local screening projector is consequently
\begin{equation}
P_v=\tfrac14\Pi_v^{(1)}-\mathbf Q_v\!\cdot\!\mathbf B_v.
\label{eq:app-local-screening}
\end{equation}
It gives \(1/4-(-3/4)=1\) on the singlet and \(1/4-1/4=0\) on
the triplet. On empty or doubly occupied sites the dynamical matter
is color neutral, so both terms vanish. Thus \(P_v\) tests whether
the source is screened; it does not create the singlet.

\paragraph{Endpoint and flux measurements.--}
With \(\langle O\rangle_t=\bra{\psi(t)}O\ket{\psi(t)}\), the three
screening observables distinguish an average from two joint
probabilities:
\begin{align}
S_{\rm end}(t)
 &= \tfrac12\bigl(\langle P_A\rangle_t+\langle P_B\rangle_t\bigr),
\\
p_{\rm both}(t)
 &= \langle P_A P_B\rangle_t,
\\
p_{\rm scr,0}(t)
 &= \langle P_A P_B\prod_{\ell}\Pi_{\ell}^{(j=0)}\rangle_t .
\end{align}
An outcome with only one endpoint screened contributes \(1/2\) to
\(S_{\rm end}\) but zero to \(p_{\rm both}\). The link projector
\(\Pi_{\ell}^{(j=0)}\) selects zero electric flux on link \(\ell\);
the link itself remains present. These link projectors commute with
the endpoint tests, so their product requires both sources to be
screened \emph{and} every link to carry zero flux in the same
outcome. The product runs over four links for one plaquette and
seven for two. If both sources are screened but flux remains
elsewhere on the lattice, the outcome contributes to \(p_{\rm both}\)
but not to \(p_{\rm scr,0}\).

\section{Krylov reduction and validation}

\paragraph{What is being reduced?--}
The electric-flux cutoff determines which link representations belong
to the theory. Once that cutoff is fixed, the Hamiltonian acts on a
gauge-invariant sector of dimension $D=54$ for one plaquette and
$D=977$ for two plaquettes. The Krylov reduction asks a different question: how
large a space is needed to follow one prepared string $\ket{\psi_0}$
for a specified time? It does not lower the flux cutoff or discard a
chosen set of string paths. Its basis vectors are linear combinations
of the allowed gauge and matter configurations.

\paragraph{Constructing the basis on a classical computer.--}
We start with the normalized initial string, $q_0=\ket{\psi_0}$.
To obtain the next basis vector, we compute $Hq_0$, subtract its
component along $q_0$, and normalize what remains. We then apply $H$
to the new vector, removing its components along all previously
constructed vectors before normalizing. Repeating this procedure with
reorthogonalization gives a matrix $Q_K$ whose $K$ columns span
\[
\mathcal K_K(H,\ket{\psi_0})
 =\operatorname{span}\{\ket{\psi_0},H\ket{\psi_0},\ldots,
                        H^{K-1}\ket{\psi_0}\}.
\]
The reason for this choice follows from the expansion of
$e^{-itH}\ket{\psi_0}$: through order $t^{K-1}$, every term lies in
this space. This does not guarantee accuracy at a given finite time;
that is what we test below.

\paragraph{What runs on the quantum processor?--}
On the classical computer we form the reduced Hamiltonian and each
reduced observable,
\[
H_K=Q_K^\dagger H Q_K,\qquad O_K=Q_K^\dagger OQ_K.
\]
For example, at $t=0.85$ on two plaquettes, $Q_{32}$ has 977 rows
and 32 columns, whereas $H_{32}$ is only $32\times32$. The hardware
therefore needs five qubits to label the 32 basis vectors; it does
not store their 977 components. Because the first column of $Q_K$ is
$\ket{\psi_0}$, the initial string has reduced coordinates
$e_0=(1,0,\ldots,0)^T$, encoded as the all-zero qubit state.
This bitstring labels the \emph{initial flux string}, not a lattice
with zero flux.

For each requested evolution time $t$, we compute $e^{-itH_K}$
classically and compile it into a circuit. The processor starts in
the all-zero state, executes that circuit, and measures the encoded
observables $O_K$. Each time is a separate calculation starting from
the same initial string. The electric, magnetic, mass, and hopping
terms enter a single matrix exponential; they are not applied in
successive Trotter steps. There is therefore no Trotter time-step
error, although the Krylov reduction, circuit synthesis, and hardware
execution can each introduce error.

\paragraph{Choosing and validating $K$.--}
For each requested time, we test candidate dimensions in increasing
order and retain the first that passes both a state test and an
observable test. Both tests are performed classically. To compare
states of the same dimension, we first map the reduced prediction
back into the physical sector:
\[
\ket{\psi_K(t)}=Q_K e^{-itH_K}e_0,\qquad
\ket{\psi_{\rm exact}(t)}=e^{-itH}\ket{\psi_0}.
\]
We require the squared overlap
$|\langle\psi_{\rm exact}(t)|\psi_K(t)\rangle|^2$ to be at least
$0.999$. We also compare the expectation of each tested observable
in these two states. The first test checks the state as a whole; the
second checks the quantities from which we draw our physics conclusions.

For one plaquette, the candidate list is $K=2,\ldots,24$. We require
absolute errors no larger than $0.01$ in the shortest-string
probability, electric Casimir per link, single-occupancy density,
staggered-occupation proxy, and mean endpoint screening. Both tests
must pass at every sampled time from zero through the requested time,
with spacing $\Delta t=0.01$. This spacing specifies when we
\emph{check} the solution, not how we evolve it. For two plaquettes,
the candidate list begins $4,6,8,12,16,24,32$ and extends to $320$.
Here both tests are applied at the requested time itself, with an
absolute-error tolerance of $0.001$ for the seven reported observables
and the additional offline check $\langle P_A P_B\rangle_t$.
The thresholds, not an AI prediction, determine which $K$ is accepted.

At $t=(0.25,0.45,0.65,0.85)$, the first passing dimensions are
$K=(6,6,9,9)$ for one plaquette and $K=(8,12,24,32)$ for two plaquettes.
Thus the largest dimensions needed in these searches were 9 and 32. These tests validate the
\emph{reduction} for the stated initial string and sampled times.
We test \emph{circuit synthesis} separately by comparing the
noiseless compiled circuit with ideal reduced-space evolution.
Agreement in either offline test does not establish hardware accuracy
or guarantee that the same $K$ suffices for a different initial state
or a longer evolution.

\section{AI-assisted circuit synthesis and gate counts}
\label{sec:sm-circuit-synthesis}
Fitting the states into five qubits did not guarantee a short circuit.
For two plaquettes at $t=0.85$, standard compilation of the
32-state evolution still required 957 \gate{CZ} gates for one measurement
on the IBM Kingston. We therefore tested whether fewer gates could give the
same physics to the specified accuracy. We first set the
Hamiltonian, reference calculation, and error tolerances. Then we used AI
to help extend the search over gate arrangements, depths,
and starting parameters and to implement the checks on its output.
Qiskit fitted the gate angles for each candidate. For the two
late-time, two-plaquette circuits we extended the search to greater
depths and additional starting parameters without loosening the
tolerances. The comparison below measures the benefit of this
workflow over standard compilation of the same matrix.

\paragraph{Circuit acceptance criteria.--}
Before running a circuit on hardware, we test it in a noiseless
simulation. Our reference is the exact evolution of the initial string
in the full gauge-invariant sector: 54 states for one plaquette and
977 for two plaquette. We distinguish two tests. The first asks how accurately
the circuit evolves the particular string prepared in the experiment.
The second compares the circuit with the intended evolution operator
on the entire qubit register. These tests are not equivalent.

\paragraph{Assigned and unused qubit labels.--}
A register of $q$ qubits has $d=2^q$ binary labels. We assign the
first $K$ labels to the $K$ Krylov basis vectors. For example, when
$K=6$, three qubits provide eight labels: $000$ through $101$ are
assigned, while $110$ and $111$ are unused. The label $000$ represents
the initial string, not a state with zero electric flux.

Let $V$ be the candidate circuit. Starting from the all-zero register,
it produces the state
\[
V\ket{0\cdots0}=\sum_{r=0}^{d-1}a_r\ket{r},
\]
where $r$ is the integer represented by a binary label and $|a_r|^2$
is the probability of measuring it. The total probability on unused
labels is
\[
p_{\rm unused}=\sum_{r=K}^{d-1}|a_r|^2.
\]
For $K=6$, this is $|a_6|^2+|a_7|^2$. When $K=d$, every label is
assigned and $p_{\rm unused}=0$ by construction.

\paragraph{Accuracy for the prepared string.--}
To compare the circuit output with the full-sector calculation, we
map the assigned amplitudes back into the physical basis using the
matrix $Q_K$ of Krylov basis vectors:
\[
\ket{\phi}=Q_K(a_0,\ldots,a_{K-1})^T,\qquad
\ket{\psi(t)}=e^{-itH}\ket{\psi_0}.
\]
Here $\ket{\phi}$ is the circuit prediction and $\ket{\psi(t)}$ is
the exact state at the same time. Since the columns of $Q_K$ are
orthonormal, $\langle\phi|\phi\rangle=1-p_{\rm unused}$. We do not
scale $\ket{\phi}$ back to unit norm: doing so would redistribute the
missing probability among the assigned labels.

We calculate one error for the state and a separate error for each
observable $O$:
\begin{align}
\epsilon_{\rm state}
 &=1-|\langle\psi(t)|\phi\rangle|^2,\\
\epsilon_O
 &=\left|\langle\phi|O|\phi\rangle-
          \langle\psi(t)|O|\psi(t)\rangle\right|.
\end{align}
For both lattices we require $\epsilon_{\rm state}\leq10^{-3}$,
corresponding to a squared overlap of at least $0.999$. For one
plaquette, we require $\epsilon_O\leq10^{-2}$ for each of five
observables: shortest-string probability $P_{\rm str}$, electric
Casimir per link $C$, single-occupancy density $p_{\rm mes}$,
staggered-occupation proxy $p_{\rm bar}$, and mean endpoint screening
$S_{\rm end}$. We also require $p_{\rm unused}\leq10^{-5}$. For two
plaquettes, the absolute error must be at most $10^{-3}$ for each of
the seven reported observables and for the additional offline check
$\langle P_A P_B\rangle_t$, which tests simultaneous endpoint screening
without requiring zero flux. We also require $p_{\rm unused}\leq10^{-3}$.
In both cases, each observable must pass separately.

\paragraph{Process fidelity: a one-qubit example.--}
A circuit can evolve the prepared state correctly without implementing
the intended operator. Suppose the intended one-qubit operation is the
identity, $U_{\rm tar}=I$, but the circuit applies the phase-flip gate
$V=Z$. For the input $\ket{0}$, the outputs agree exactly:
\[
I\ket{0}=Z\ket{0}=\ket{0}.
\]
The state fidelity is one, and every observable has the correct value
for this input. For a superposition, however, the outputs are
orthogonal:
\[
I\frac{\ket{0}+\ket{1}}{\sqrt{2}}
 =\frac{\ket{0}+\ket{1}}{\sqrt{2}},\qquad
Z\frac{\ket{0}+\ket{1}}{\sqrt{2}}
 =\frac{\ket{0}-\ket{1}}{\sqrt{2}}.
\]
The difference is the relative sign, which the test on $\ket{0}$
alone cannot detect.

Process fidelity retains this sign information. For input $\ket{r}$,
the overlap of the intended and actual outputs is
$\langle r|U_{\rm tar}^\dagger V|r\rangle$. Summing these complex
overlaps over the $d$ input labels gives
$\operatorname{Tr}(U_{\rm tar}^\dagger V)$. The process fidelity is
the squared magnitude of their average:
\[
F_{\rm proc}
 =\left|\frac{\operatorname{Tr}(U_{\rm tar}^\dagger V)}{d}\right|^2.
\]
In the example, the two overlaps are $+1$ and $-1$, giving
$F_{\rm proc}=|(1-1)/2|^2=0$. Had the circuit applied $I$ as
intended, both overlaps would have been $+1$ and $F_{\rm proc}=1$.
This is a whole-register comparison, not a worst-case error bound
for every possible input.

\paragraph{Circuit selection and final checks.--}
For both lattices, the compiler fits the entire target unitary:
$U_{\rm tar}$ acts as $e^{-itH_K}$ on the assigned labels and as the
identity on unused labels. The difference between the two searches
lies in how a fitted circuit was \emph{accepted}. For one plaquette,
we required $1-F_{\rm proc}\leq10^{-4}$ in addition to the state,
observable, and unused-label tests. Among passing circuits we selected
the one with the fewest logical \gate{CX} gates. For equal gate
counts, we chose the smaller maximum observable error, followed by
the smaller process infidelity if a tie remained.

For two plaquettes, we selected circuits by their accuracy for the
prepared string, the input used in the experiment. Process infidelity
was recorded at $t=0.25$ and $0.45$, but not in the extended search
at $t=0.65$ and $0.85$. It was neither an acceptance criterion nor
a tie-breaker. To compare the two lattices on the same footing, we
subsequently evaluated the same trace formula for all four saved
two-plaquette circuits:
\[
\begin{array}{c|cccc}
t & 0.25 & 0.45 & 0.65 & 0.85 \\ \hline
1-F_{\rm proc}
 & 9.5\times10^{-6} & 1.1\times10^{-9}
 & 6.1\times10^{-5} & 9.9\times10^{-5}
\end{array}
\]
All four satisfy the one-plaquette threshold of $10^{-4}$, although
that threshold was not used to select them. These values compare the
noiseless circuit with the \emph{reduced target unitary}; they are
not hardware fidelities.

Finally, we checked all eight observables on the selected noiseless
circuits, including the joint screening probabilities not used in the
one-plaquette search. Across the four evolution times, the largest
absolute observable differences from \emph{full-sector evolution}
were $0.0063$ for one plaquette and $0.00093$ for two. These are
differences between calculated expectation values, not experimental
error bars.

\paragraph{Compiler settings.--}
We first used \texttt{scipy.linalg.expm} to compute the target evolution
matrix $e^{-itH_K}$ on a classical computer. On unused qubit labels,
the target acts as the identity: it leaves those labels unchanged.
We then built two circuits for the same matrix. The baseline
(non-AQC) uses Qiskit to express the matrix in single-qubit gates
$\gate{R_z}$, $\gate{\sqrt{X}}$, and $\gate{X}$, and the two-qubit controlled-NOT gate
(\gate{CX}). We used optimization level 3, seed 17, and
\texttt{approximation\_degree=1.0}, which requests no deliberate
approximation. After removing an overall phase, which does not affect
measurements, the largest difference between the target and circuit
output vectors over all normalized inputs was below $10^{-8}$.

Approximate quantum compilation (AQC) instead fits the gate angles
of a chosen circuit to reproduce the target with fewer entangling
gates. We used Qiskit's \texttt{aqc} method at optimization level 0.
The selected circuits used the \texttt{spin} gate pattern with
entangling gates between neighbors along a line.
Table~\ref{tab:sm-synthesis-cost} gives the requested size of this
pattern (the AQC depth setting) and the seed that fixes the random
initialization of the fit. For one plaquette we used the default
optimizer; for two we fitted the angles with L-BFGS-B, with stopping
tolerance \texttt{ftol=1e-9} and at most 500 iterations for the first
two times and 600 for the last two. The saved Qiskit circuit files
(QPY) contain the fitted gates, so the search need not be repeated.

To compare hardware costs, we placed both circuits on the same
connected qubits of IBM Kingston, using the first $q$ entries of
$(97,107,106,105,117)$ for a $q$-qubit circuit. We fixed this initial
assignment (\texttt{trivial} layout) and used \texttt{sabre} routing
to accommodate the device connections, with optimization level 1
and seed 812. The \emph{logical} \gate{CX} count refers to the
evolution circuit before this step. The \emph{native} \gate{CZ} count
is the number of controlled-phase gates in the resulting hardware
circuit. For two plaquettes at $t=0.85$, AQC reduces this count from
957 to 260: 697 fewer entangling gates per execution of an evolved
measurement circuit. The $72.8\%$ reduction is in gate count, not
in the error of a measured observable.

\begin{table*}[t]
\centering
\caption{Circuit costs for measuring the probability that both static
charges are screened and all links carry zero flux. Each pair gives
the baseline first and AQC second. $K$ is the Krylov dimension.
A measurement setting is one choice of single-qubit measurement bases;
the ``Settings'' column counts distinct choices, not repetitions.
Logical \gate{CX} counts refer to evolution alone. Native \gate{CZ}
counts and native depths refer to one evolved measurement circuit on
Kingston, excluding repetitions, calibration, and controls. Native
depth counts sequential layers of operations after device compilation;
it is not the requested AQC depth.}\vspace{0.5cm}
\label{tab:sm-synthesis-cost}
\begin{tabular}{ccccccccc}
\hline\hline
Plaquettes & $t$ & $K$ & AQC (depth, seed) & Settings
 & Logical \gate{CX} & Native \gate{CZ} & Native depth & \gate{CZ} reduction \\
\hline
1 & 0.25 &  6 & $(13,2)$   &  14 &  19/13  &  37/13  & 157/84   & $64.9\%$ \\
1 & 0.45 &  6 & $(14,1)$   &  14 &  19/14  &  37/14  & 157/90   & $62.2\%$ \\
1 & 0.65 &  9 & $(65,2)$   &  40 &  95/65  & 206/65  & 780/264  & $68.4\%$ \\
1 & 0.85 &  9 & $(65,0)$   &  40 &  95/65  & 206/65  & 780/264  & $68.4\%$ \\
\hline
2 & 0.25 &  8 & $(14,0)$   &  14 &  19/14  &  37/14  & 157/90   & $62.2\%$ \\
2 & 0.45 & 12 & $(80,0)$   &  41 &  95/80  & 206/80  & 780/324  & $61.2\%$ \\
2 & 0.65 & 24 & $(260,11)$ & 122 & 423/260 & 957/260 & 3476/786 & $72.8\%$ \\
2 & 0.85 & 32 & $(260,19)$ & 122 & 423/260 & 957/260 & 3476/786 & $72.8\%$ \\
\hline\hline
\end{tabular}
\end{table*}

\section{Observable reconstruction and leakage}

The screening probability $p_{\rm both}=\langle P_A P_B\rangle$
measures how often both static charges are screened simultaneously
by dynamical fermions. Here $P_A$ and $P_B$ project onto local
color singlets at the two charged sites. Both charges can be screened
while electric flux remains elsewhere on the lattice. We therefore
also calculate
\[
p_{\rm scr,0}=\left\langle P_A P_B
\prod_{\ell=1}^{N_\ell}\Pi_\ell^{(j=0)}\right\rangle,
\]
which requires zero flux on every lattice link. The difference
$p_{\rm both}-p_{\rm scr,0}$ gives the probability that both charges
are screened but some electric flux remains.

\paragraph{Reconstructing observables from quantum measurements.--}
In our encoding, individual qubits do not represent particular
lattice sites or gauge links. Instead, the binary labels of the
qubit register represent Krylov basis vectors, each of which can
be a superposition of several physical configurations. Consequently,
we cannot determine whether the charges are screened simply by
reading the qubits.

To measure either screening probability, we first express the
corresponding physical projector $O$ in the Krylov basis,
\[
\widetilde O=(Q_K^\dagger OQ_K)\oplus 0.
\]
The additional zero block assigns zero contribution to unused
binary labels. We then express this matrix as a sum of operators
that can be measured directly on the quantum processor:
\[
\widetilde O=\sum_P c_P P,\qquad
c_P=\frac{1}{2^q}\operatorname{Tr}(P\widetilde O),
\]
where $q$ is the number of qubits and $P$ is a product of
single-qubit Pauli operators $I,X,Y,$ and $Z$. The coefficients
$c_P$ are calculated classically before hardware execution.

Each execution of a measurement circuit, called a shot, returns
a string of binary digits. For example, when measuring
$Z\otimes Z$, the outcomes $00$ and $11$ contribute $+1$, whereas
$01$ and $10$ contribute $-1$. Averaging these contributions over
repeated shots gives $\langle Z\otimes Z\rangle$. We repeat this
procedure for the other Pauli products and reconstruct the desired
observable as
\[
\langle\widetilde O\rangle=\sum_P c_P\langle P\rangle.
\]
Several Pauli products can be measured simultaneously using the
same choice of measurement bases. The recorded measurements contain
all the information needed to reconstruct both screening
probabilities. Since the two estimates share measurement data,
their statistical uncertainties are correlated.

\paragraph{Ideal simulation and hardware measurements.--}
In the noiseless simulation, we evaluate the observable directly
using the quantum state before measurement and the corresponding
matrix $\widetilde O$. On hardware, we reconstruct the same quantity
from the measured bitstrings, following the measurement bases and
qubit ordering specified for each circuit. In both cases, the
observable must correspond to the same lattice geometry, evolution
time, and Krylov encoding as the circuit.

\paragraph{Leakage into unused binary labels.--}
A separate measurement determines how often the processor returns
a binary label that does not represent any of the retained Krylov
basis vectors. For example, four qubits provide $2^4=16$ possible
binary labels. For $K=9$, only nine are assigned to Krylov basis
vectors, leaving seven unused.

In the earlier one-plaquette AQC hardware runs, these seven unused
labels accounted for approximately $9.6\%$ of the measured outcomes
at $t=0.65$ and $9.1\%$ at $t=0.85$. We refer to this probability
as leakage from the encoded Krylov space. Since the unused labels
have no assigned physical interpretation, these measurements do
not directly establish a violation of Gauss's law. They also do
not measure whether a superconducting qubit has been excited
beyond its two computational levels, which is a different form
of hardware leakage.

\section{Joint screening on IBM Kingston}
\label{app:real-kingston}
We compare AQC and non-AQC using ten matched Kingston jobs. Both
variants used the same initial qubit layout, measurement settings,
and shots per circuit: 128 for one plaquette and 256 for two. These
runs are distinct from the Boston measurements in the main text and
from the earlier one-plaquette AQC-only runs with 2048 shots per circuit.

\begin{figure}[t]
    \centering

    \includegraphics[height=6cm,width=\columnwidth]{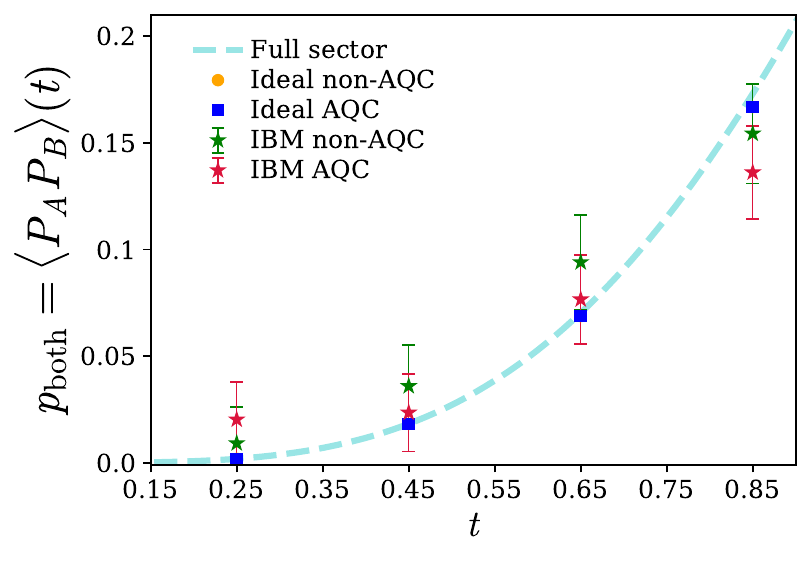}
    \par\vspace{-2mm}

    \includegraphics[height=6cm,width=\columnwidth]{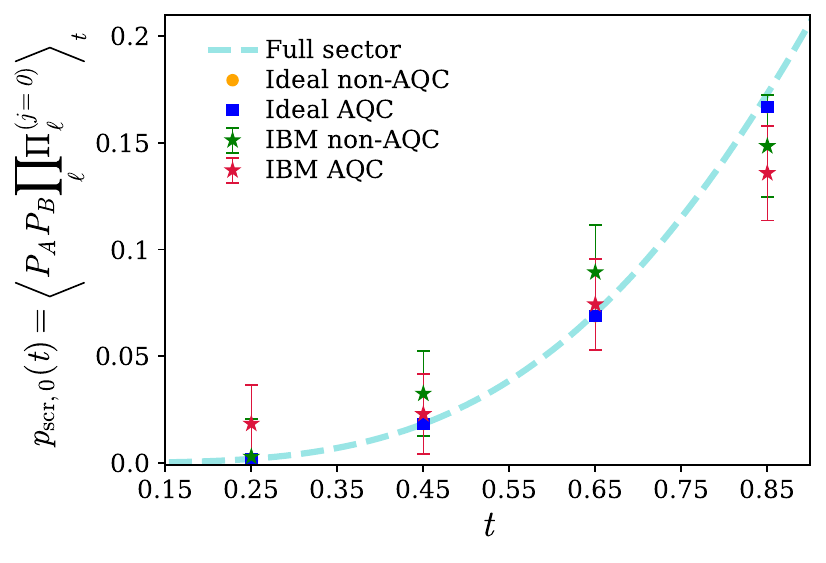}

    \vspace{-2mm}
    \caption{One plaquette: absolute probabilities for both charges to
    be screened (7, top) and for both to be screened with all four links
    flux-free (8, bottom). Points with bars are IBM Kingston measurements;
    the other series show the 54-state reference and the two noiseless
    circuits. The IBM Kingston results are reported without restricting 
    the estimated probabilities, allowing statistical fluctuations
    and uncertainties from readout mitigation to remain visible.}
    \label{fig:kingston-all-1p}
    \vspace{-3mm}
\end{figure}

\begin{figure}[t]
    \centering

    \includegraphics[height=6cm,width=\columnwidth]{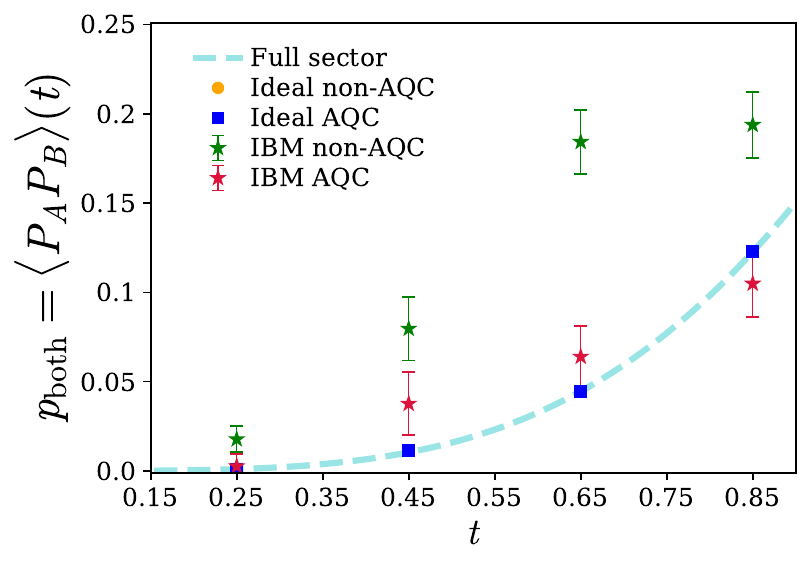}
    \par\vspace{-2mm}

    \includegraphics[height=6cm,width=\columnwidth]{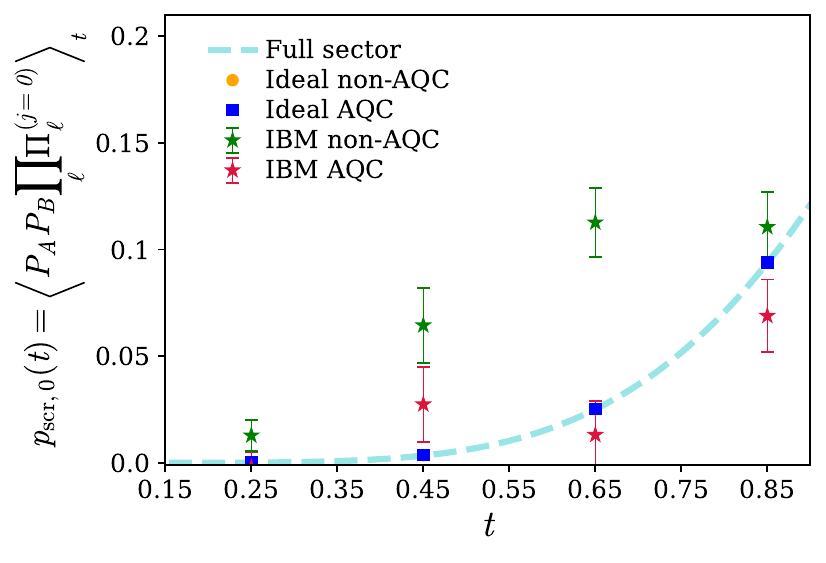}

    \vspace{-2mm}
    \caption{Two plaquettes: absolute probabilities in the same order
    as Fig.~\ref{fig:kingston-all-1p}. Here the observable requires all
    seven links to be flux-free. The reference uses 977 states.
    The IBM Kingston results are reported without restricting the
    estimated probabilities, allowing statistical fluctuations
    and uncertainties from readout mitigation to remain visible.}
    \label{fig:kingston-all-2p}
    \vspace{-3mm}
\end{figure}

Figures~\ref{fig:kingston-all-1p} and~\ref{fig:kingston-all-2p}
show the absolute probabilities after evolution on one and two
plaquettes, respectively. In each figure, the upper panel requires
both static charges to be screened; the lower panel also requires
every link to carry zero flux. The two panels use the same shots.

The distinction between the two projectors is visible even without
hardware noise. At $t=0.85$ the one-plaquette reference gives
$0.17310$ for both charges screened and $0.17305$ with the zero-flux
condition added. On two plaquettes the corresponding probabilities
are $0.12267$ and $0.09379$: about $0.02888$ of the probability lies
in configurations with screened ends and residual flux. These are
properties of the specified geometry, initial state, and time, not a
volume-scaling law.

For each circuit, we used its measured bit order to apply the readout
calibration. To estimate counting uncertainty we resampled the physics
and calibration counts 1000 times, sharing each job part's resampled
calibration across observables and circuit variants. The bars show
one bootstrap standard deviation of each absolute estimate. They
do not include device drift or measure the discrepancy from exact
evolution. Small horizontal offsets separate hardware markers taken
at the same evolution time.

\section{Endpoint screening and residual flux}
The two-plaquette probability is lower for two distinct reasons:
both static charges are less likely to be screened at the same time,
and, even when both are screened, electric flux is more likely to
remain elsewhere. At $t=0.85$, the full-sector evolution gives
$p_{\rm both}=0.173097$ and $p_{{\rm src},0}=0.173048$ for one plaquette, compared with
$p_{\rm both}=0.122667$ and $p_{{\rm src},}=0.093786$ for two plaquettes. Here $p_{\rm both}$ counts all
outcomes with both charges screened, whereas $p_{{\rm src},0}$ also requires
zero flux on every link. Of the $0.07926$ decrease in $p_{{\rm src},0}$ between
the two geometries, $0.05043$ comes from the lower probability of
simultaneous screening and $0.02883$ from the greater probability
of residual flux in screened outcomes. The lower $p_{\rm both}$ is a
dynamical result for the chosen initial strings, which span two and
three links, respectively; Gauss's law alone does not predict it.

Gauss's law  explains why the residual flux can take different
forms. At a screened corner, the static charge and dynamical fermion
form a color singlet, so the two incident link ends must also combine
to a singlet. A single $j=\tfrac12$ link at that corner is therefore
forbidden. On one plaquette every link touches a static charge:
residual flux is allowed, but cannot occupy just one link. The
evolution leaves flux in only $0.0284\%$ of the both-screened
outcomes at $t=0.85$. On two plaquettes, the middle link of the
initial string touches neither static charge and can retain flux
between dynamical fermions even after both static charges are
neutralized. Residual flux occurs in $23.54\%$ of the both-screened
outcomes; flux on that middle link alone accounts for $72\%$ of
$p_{\rm both}-p_{{\rm src},0}$. Thus Fig.~5 distinguishes the screening of the original
sources from the disappearance of all electric flux, two outcomes
that nearly coincide in Fig.~4.


\section{Quantum Circuits}\label{App:circuit}

\begin{table*}[h!]
    \centering
    \caption{Circuit statistics used in the experiments on IBM\_Boston. The circuit depth, \gate{CZ} depth, and number of \gate{CZ} gates with respect to $t$ after transpilation in Qiskit.}
    \label{tab:GN-statistics-1st-DOA-RZZ}
    \vspace{0.5cm}
    \begin{tabular}{c|c|c|c||c|c|c}
        \hline
        & \multicolumn{3}{c||}{~~~~~One Plaquette~~~~~} & \multicolumn{3}{c}{~~~~~Two Plaquettes~~~~~} \\
        \cline{2-7}
        $~~~~t~~~~$ & ~~Circuit depth~~ & ~~\gate{CZ} depth~~ & ~~No. of \gate{CZ}~~ & ~~Circuit depth~~ & ~~\gate{CZ} depth & No. of \gate{CZ}~~ \\
        \hline
        \hline
        0.25 & 70 & 13 & 13 & 75 & 14 & 14 \\
        \hline
        0.45 & 75 & 14 & 14 & 270 & 53 & 80 \\
        \hline
        0.65 & 220 & 43 & 65 & 655 & 130 & 260 \\
        \hline
        0.85 & 220 & 43 & 65 & 655 & 130 & 260 \\
        \hline
    \end{tabular}
    \vspace{0.2cm}
    
\end{table*}

\begin{figure*}[t]
    \centering
    \includegraphics[width=0.99\textwidth]{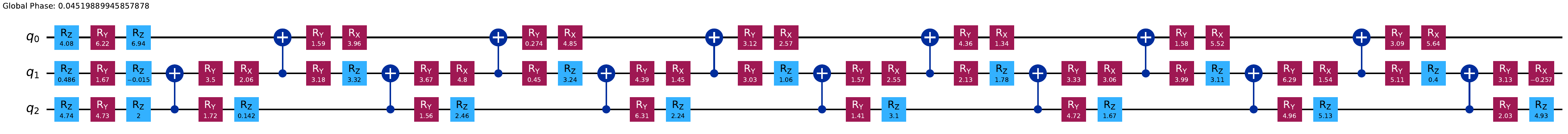}%
    \vspace{0mm}
    \caption{One plaquette AQC circuit diagram at $t=0.25$ before Qiskit transpilation}
    \label{fig:circuit_2plaq_t0.25}
    \vspace{0mm}
\end{figure*}

\begin{figure*}[t]
    \centering
    \includegraphics[width=0.99\textwidth]{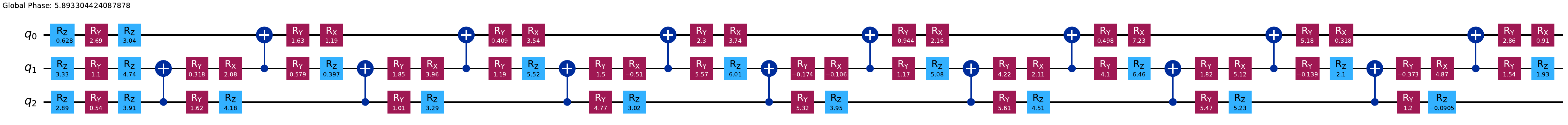}%
    \vspace{0mm}
    \caption{One plaquette AQC circuit diagram at $t=0.45$ before Qiskit transpilation}
    \label{fig:circuit_2plaq_t0.45}
    \vspace{0mm}
\end{figure*}

\begin{figure*}[t]
    \centering
    \includegraphics[width=0.99\textwidth]{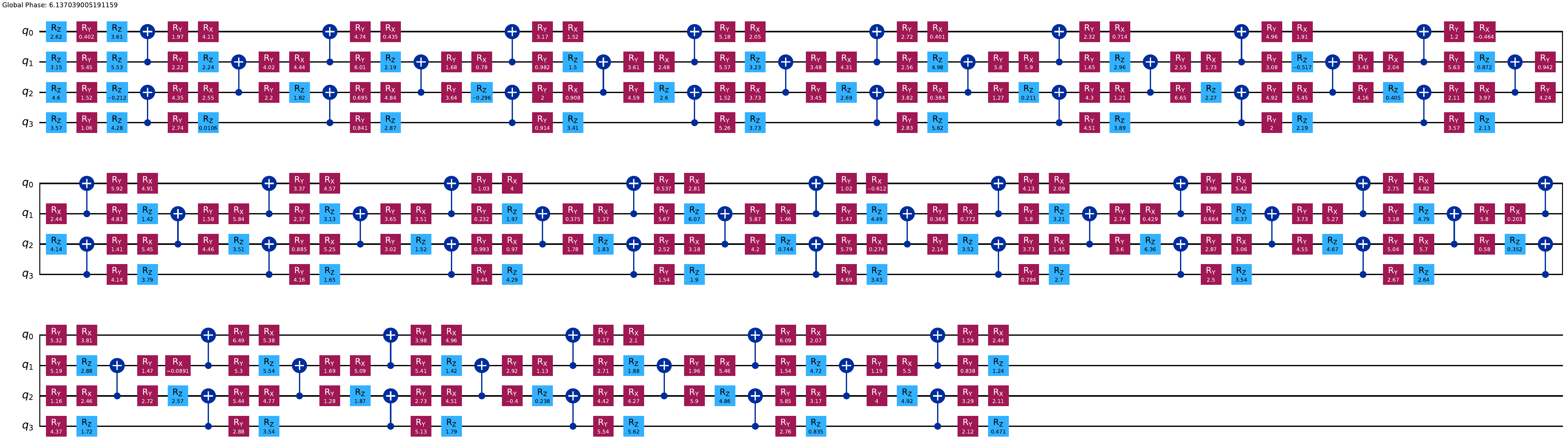}%
    \vspace{0mm}
    \caption{One plaquette AQC circuit diagram at $t=0.65$ before Qiskit transpilation}
    \label{fig:circuit_2plaq_t0.65}
    \vspace{0mm}
\end{figure*}

\begin{figure*}[t]
    \centering
    \includegraphics[width=0.99\textwidth]{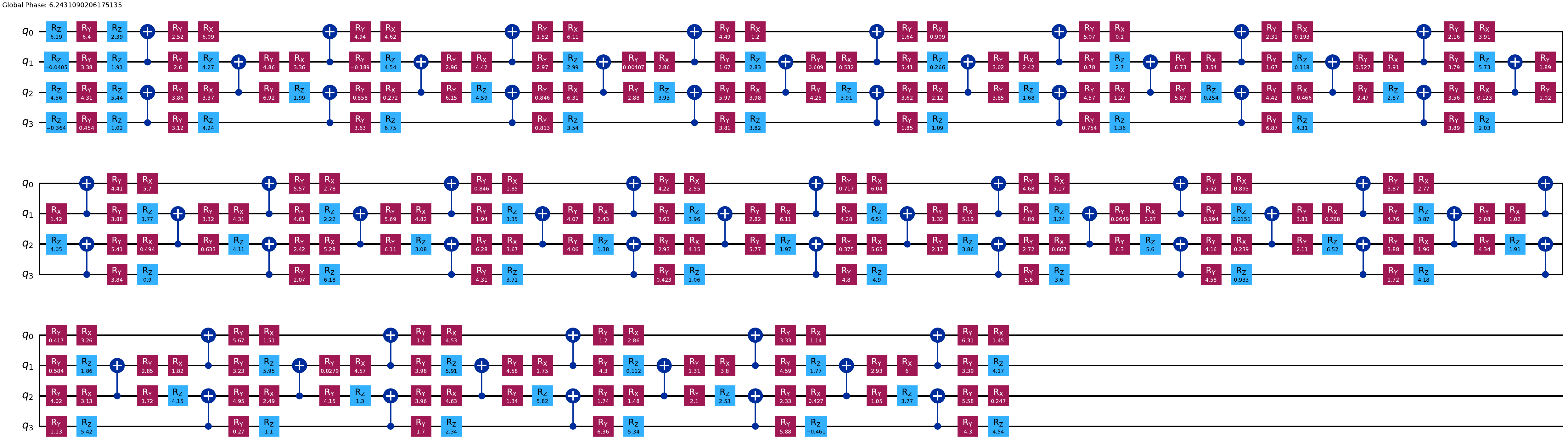}%
    \vspace{0mm}
    \caption{One plaquette AQC circuit diagram at $t=0.85$ before Qiskit transpilation}
    \label{fig:circuit_2plaq_t0.85}
    \vspace{0mm}
\end{figure*}


\begin{figure*}[t]
    \centering
    \includegraphics[width=0.99\textwidth]{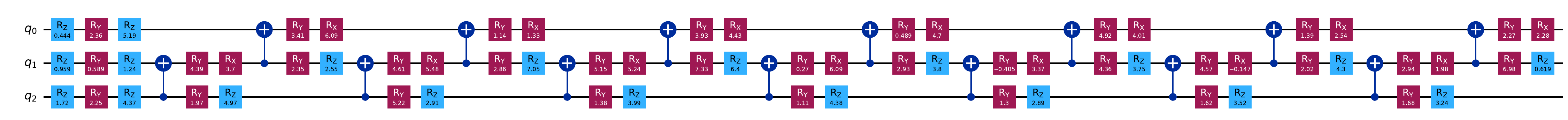}%
    \vspace{0mm}
    \caption{Two plaquettes AQC circuit diagram at $t=0.25$ before Qiskit transpilation}
    \label{fig:circuit_2plaq_t0.25}
    \vspace{0mm}
\end{figure*}

\begin{figure*}[t]
    \centering
    \includegraphics[width=0.99\textwidth]{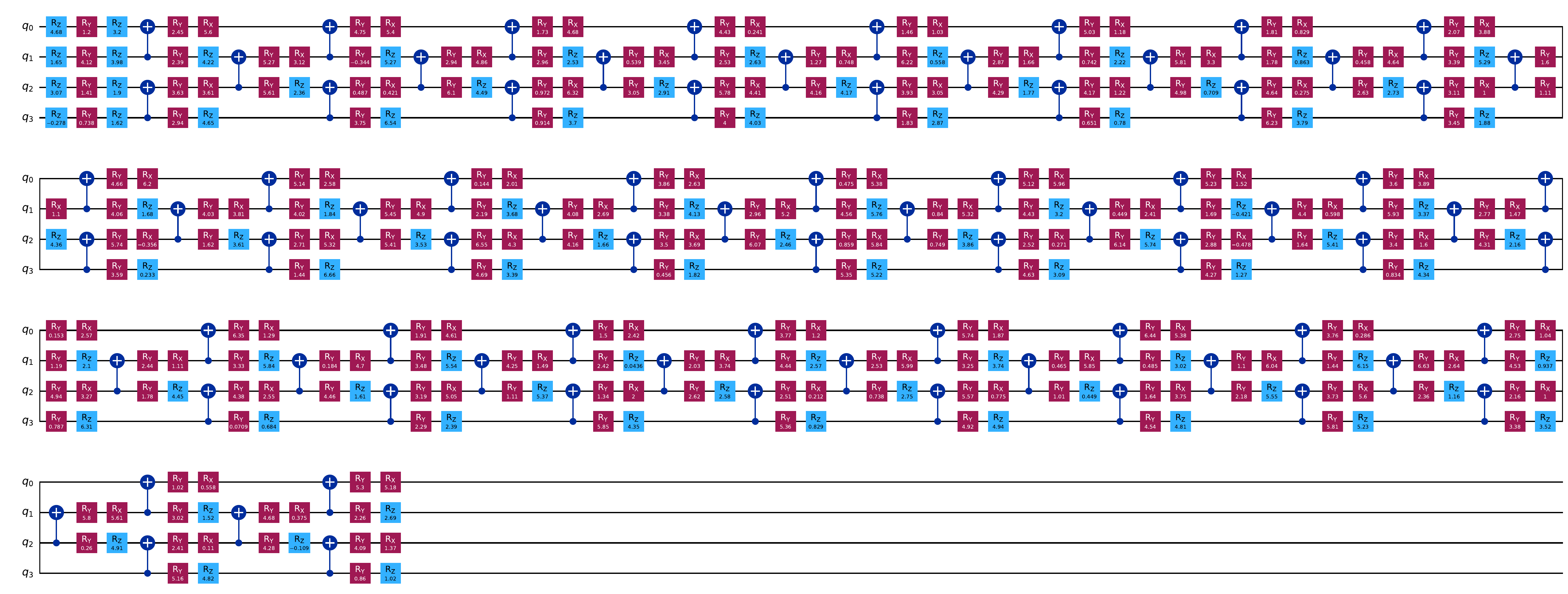}%
    \vspace{0mm}
    \caption{Two plaquettes AQC circuit diagram at $t=0.45$ before Qiskit transpilation}
    \label{fig:circuit_2plaq_t0.45}
    \vspace{0mm}
\end{figure*}

\begin{figure*}[t]
    \centering
    \includegraphics[width=0.99\textwidth]{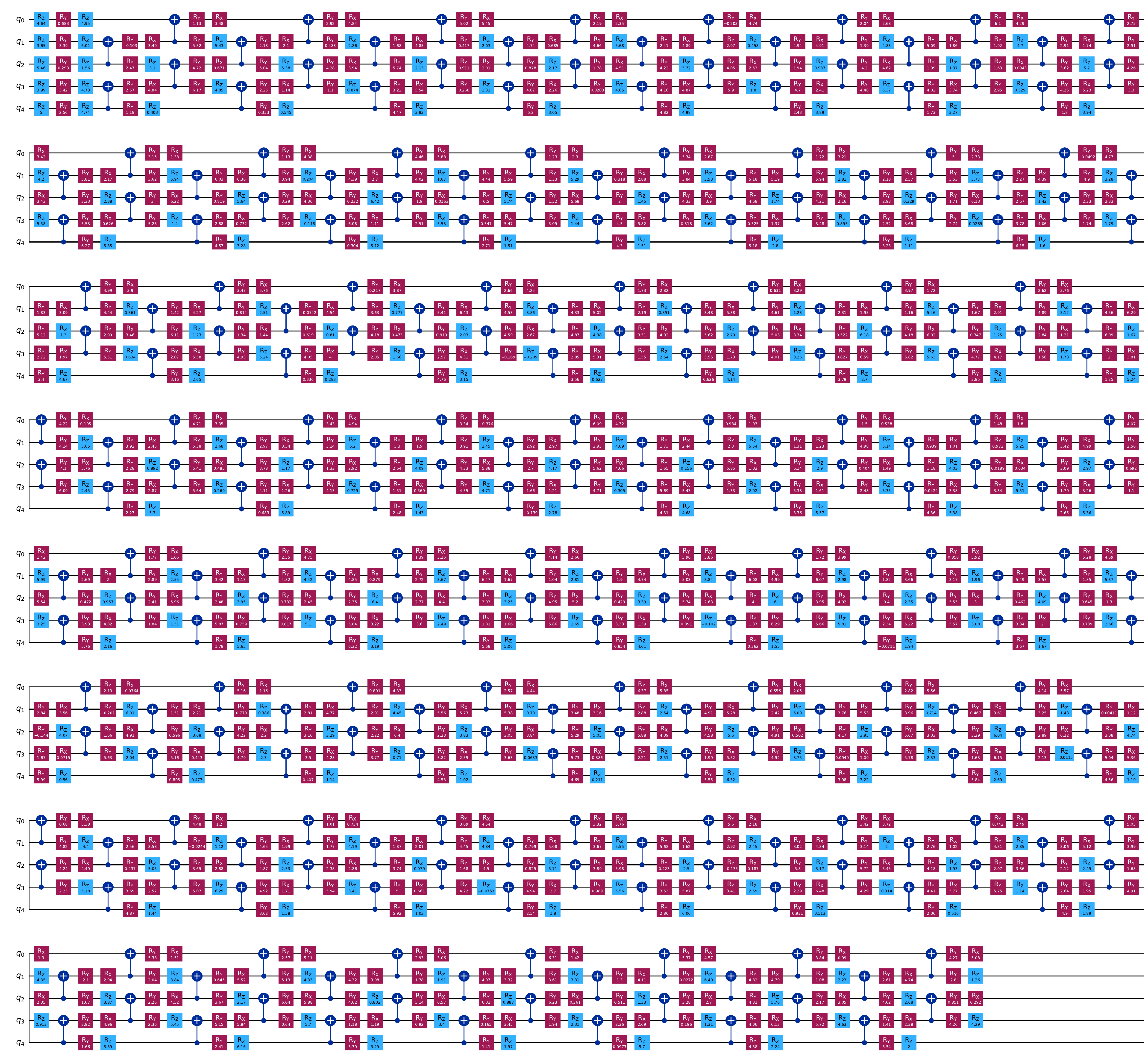}%
    \vspace{0mm}
    \caption{Two plaquettes AQC circuit diagram at $t=0.65$ before Qiskit transpilation}
    \label{fig:circuit_2plaq_t0.65}
    \vspace{0mm}
\end{figure*}

\begin{figure*}[t]
    \centering
    \includegraphics[width=0.99\textwidth]{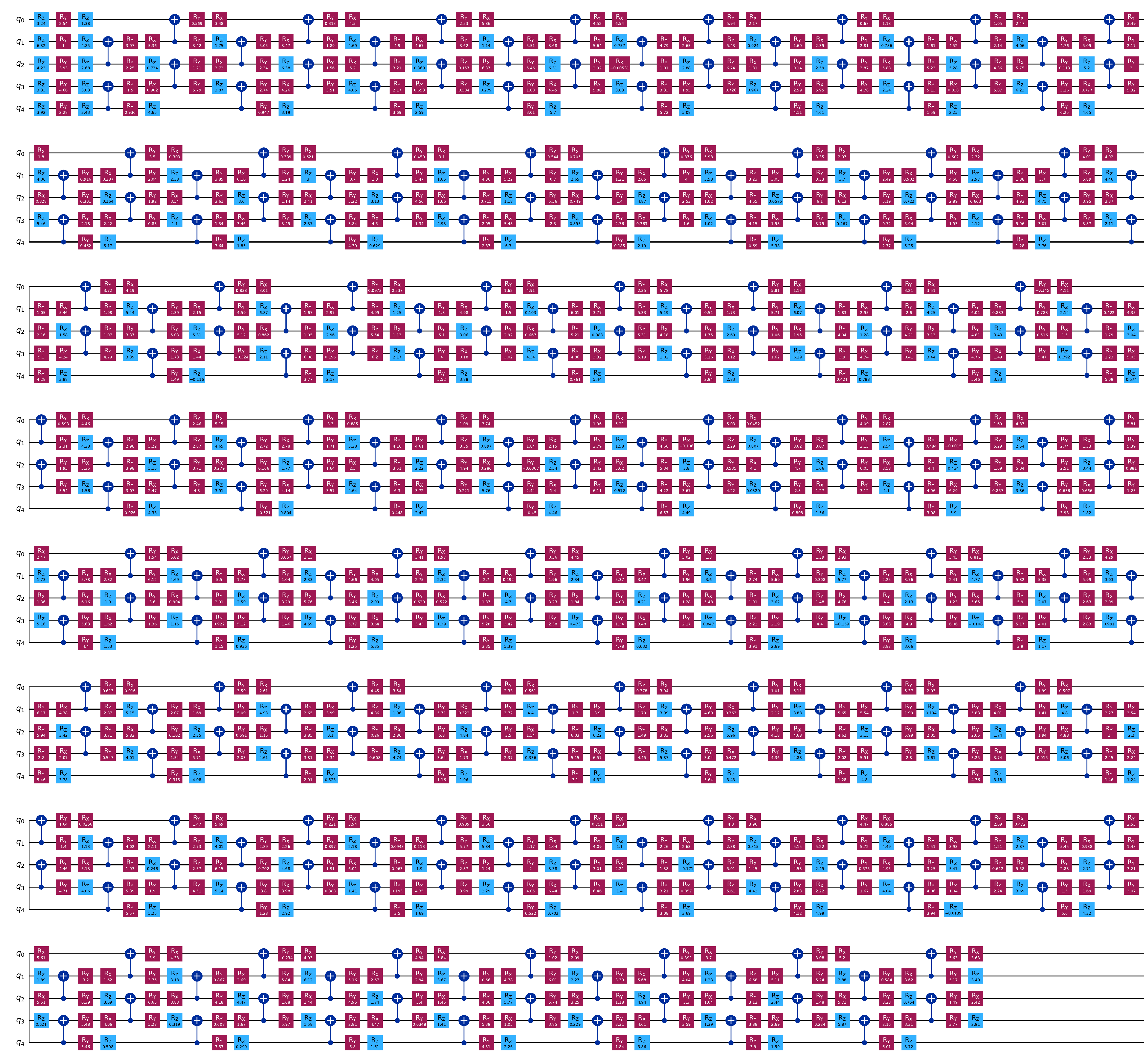}%
    \vspace{0mm}
    \caption{Two plaquettes AQC circuit diagram at $t=0.85$ before Qiskit transpilation}
    \label{fig:circuit_2plaq_t0.85}
    \vspace{0mm}
\end{figure*}


\end{document}